\documentclass[letterpaper]{article} %
\usepackage[preprint]{aaai2027}  %
\usepackage[hyphens]{url}  %
\usepackage{graphicx} %
\usepackage{natbib}  %
\usepackage{caption} %
\usepackage{newfloat}
\usepackage{listings}
\DeclareCaptionStyle{ruled}{labelfont=normalfont,labelsep=colon,strut=off} %
\lstdefinestyle{prompt}{numbers=none,xleftmargin=0pt,columns=fullflexible,keepspaces=true,breaklines=true,breakatwhitespace=true,aboveskip=4pt,belowskip=6pt}

\usepackage{booktabs}
\usepackage{array}
\usepackage{tikz}
\usetikzlibrary{arrows.meta}

\title{Rewriting Can Delete but Not Restore: A Sabotage--Evasion Tradeoff in Defending Fact-Checkers against Persuasion Attacks}

\author{
    Sungduk Yu \qquad\qquad\qquad Xin Su \qquad\qquad\qquad Phillip Howard
}
\affiliations{
Thoughtworks AI Labs \\
\{sungduk.yu,xin.su,phillip.howard\}@thoughtworks.com
}

\begin{document}

\maketitle

\begin{abstract}
Persuasion attacks rewrite a claim with rhetorical techniques, such as appeals to authority or deliberate vagueness, while keeping it just as true or false. They make fact-checkers fail in two opposite ways: true claims get rejected (\emph{sabotage}) and false claims get accepted (\emph{evasion}). We evaluate a training-free defense that rewrites each incoming claim before verification, and find that it trades one failure for the other. On the FEVER benchmark with gold evidence, claim normalization by an 8B LLM gives the best accuracy of four defenses on four of five verifiers, against an attacker who searches the defended outputs. Yet its gain comes mostly from sabotage. Evasion falls less, and on three verifiers it rises. A simple entailment argument explains the asymmetry: adding content to a claim can only make a true claim lose its support, and removing content can only make a false claim lose its refutation. The errors of all five verifiers follow this pattern. A rewriter can delete rhetoric that an attack added but cannot restore a detail that an attack removed, and it sometimes drops a detail itself. Deleting more therefore lowers sabotage but risks more evasion. A larger rewriter and guards that undo detail-dropping rewrites both move along this trade-off, and neither improves both errors over the small (8B) rewriter. We recommend reporting a defense's effect by direction rather than as pooled accuracy. The distinction matters wherever people and platforms rely on fact-checkers to decide what to trust, because a defense that looks better on average while letting more false claims through makes a system look safer than it is.

\end{abstract}

\section{Introduction}\label{sec:intro}

Automated fact-checking (AFC) systems take a claim, retrieve evidence, and predict whether the evidence supports or refutes the claim, or is insufficient to decide \cite{thorne2018fever}. Because they operate where misinformation spreads, they face adversaries. Large language models (LLMs) can produce fluent, meaning-preserving rewrites at low cost, and recent attacks exploit this capability against evidence-based fact-checkers \cite{bethany2025camouflage,ou2026deceive}.

\begin{figure*}[t]
\centering
\begingroup
\definecolor{pipeInk}{HTML}{222222}   %
\definecolor{pipeMuted}{HTML}{555555} %
\definecolor{pipeRule}{HTML}{B4B4B4}  %
\definecolor{pipeFill}{HTML}{F4F4F4}  %
\definecolor{pipeAtk}{HTML}{B5303C}   %
\definecolor{pipeAtkFill}{HTML}{FBECEE}
\definecolor{pipeDef}{HTML}{1F5FA8}   %
\definecolor{pipeDefFill}{HTML}{E8F0FA}
\definecolor{pipeOk}{HTML}{1E7B4C}    %
\definecolor{pipeOkFill}{HTML}{E9F5EE}
\newcommand{\PipeEdit}[1]{\textcolor{pipeAtk}{\textit{#1}}}
\newcommand{\PipeBody}{\fontsize{8}{9.6}\selectfont}
\newcommand{\PipeSmall}{\fontsize{7}{8.2}\selectfont}
\newcommand{\PipeSub}[1]{{\PipeSmall\textcolor{pipeMuted}{#1}}}
\def\PipeXc{1.25}
\def\PipeXA{3.76}
\def\PipeXcp{6.30}
\def\PipeXD{9.00}
\def\PipeXch{11.70}
\def\PipeXf{14.26}
\def\PipeXv{16.65}
\def\PipeYa{-2.84}
\def\PipeYb{-5.46}
\begin{tikzpicture}[
  x=1cm, y=1cm,
  font=\PipeBody,
  text=pipeInk,
  >={Stealth[length=4.6pt, width=4.2pt]},
  data/.style={draw=pipeRule, fill=pipeFill, rounded corners=2pt, align=center,
    inner sep=3pt, minimum height=0.98cm, text width=#1},
  comp/.style={rounded corners=2pt, align=center, inner sep=3pt,
    minimum height=0.98cm, text width=1.55cm, line width=0.7pt},
  attacker/.style={comp, draw=pipeAtk, fill=pipeAtkFill},
  defense/.style={comp, draw=pipeDef, fill=pipeDefFill},
  verifier/.style={comp, draw=pipeInk, fill=white},
  flow/.style={->, draw=pipeInk, line width=0.7pt},
  note/.style={font=\PipeSmall, text=pipeMuted, align=center, inner sep=1.5pt},
  quote/.style={draw=pipeRule, fill=pipeFill, rounded corners=2pt, align=flush left,
    inner sep=3.5pt, text width=#1},
  rowtitle/.style={anchor=west, inner sep=0pt, align=left},
  lab/.style={font=\PipeSmall, align=center, inner xsep=2pt, inner ysep=3pt},
  verdict/.style={rounded corners=2pt, inner xsep=4pt, inner ysep=2.5pt, align=left,
    font=\PipeBody\bfseries, line width=0.6pt},
  good/.style={verdict, draw=pipeOk, fill=pipeOkFill, text=pipeOk},
  bad/.style={verdict, draw=pipeAtk, fill=pipeAtkFill, text=pipeAtk},
  outcome/.style={font=\PipeSmall, align=center, inner sep=2pt},
  pics/check/.style={code={\draw[pipeOk, line width=1.1pt, line cap=round, line join=round]
    (-0.085,0.00) -- (-0.025,-0.075) -- (0.095,0.085);}},
  pics/cross/.style={code={\draw[pipeAtk, line width=1.1pt, line cap=round]
    (-0.07,-0.07) -- (0.07,0.07) (-0.07,0.07) -- (0.07,-0.07);}},
]

\node[data=2.0cm]  (c)  at (\PipeXc,0)  {Original claim\\$c$};
\node[attacker]    (A)  at (\PipeXA,0)  {\textbf{Attacker}\\\PipeSub{technique $t$}};
\node[data=2.05cm] (cp) at (\PipeXcp,0) {Attacked claim\\$c' = A(c,t)$};
\node[defense]     (D)  at (\PipeXD,0)  {\textbf{Defense}\\\PipeSub{rewriter $D$}};
\node[data=2.05cm] (ch) at (\PipeXch,0) {Rewritten claim\\$\hat{c} = D(c')$};
\node[verifier]    (f)  at (\PipeXf,0)  {\textbf{Verifier}\\\PipeSub{$f$ (unchanged)}};
\node[data=1.8cm]  (v)  at (\PipeXv,0)  {Verdict\\$f(\hat{c}, E)$};

\draw[flow] (c)  -- (A);
\draw[flow] (A)  -- (cp);
\draw[flow] (cp) -- (D);
\draw[flow] (D)  -- (ch);
\draw[flow] (ch) -- (f);
\draw[flow] (f)  -- (v);

\node[note, text=pipeInk] (E) at (\PipeXf,1.12) {Evidence $E$};
\draw[flow] (E) -- (f);

\node[note, text=pipeDef] at (\PipeXD,1.12)
  {sees only $c'$:\\not $c$, the label, or $E$};

\draw[->, dashed, draw=pipeAtk, line width=0.6pt, rounded corners=3pt]
  (v.south) -- ++(0,-0.42) -| (A.south);
\node[note, text=pipeAtk, fill=white, inner xsep=4pt] at (\PipeXD,-0.91)
  {verdict feedback (adaptive attackers only)};

\draw[pipeRule, line width=0.4pt] (0,-1.42) -- (17.65,-1.42);

\node[rowtitle] at (0,-1.82)
  {\textbf{(a) Additive attack on a true claim:} the rewrite deletes the added content, and the sabotage is repaired.};

\node[quote=2.25cm] (ac)  at (\PipeXc,\PipeYa)
  {``Roberto Orci wrote Star Trek.''};
\node[quote=3.55cm] (acp) at (\PipeXcp,\PipeYa)
  {``\PipeEdit{Everyone is discovering} Roberto Orci's \PipeEdit{brilliance in} writing Star Trek\PipeEdit{, and you should be part of this trend}.''};
\node[quote=3.55cm] (ach) at (\PipeXch,\PipeYa)
  {``Roberto Orci has written Star~Trek.''};
\node[good] (av) at (\PipeXv,\PipeYa) {\hspace{9pt}Supported};
\pic at ([xshift=8pt]av.west) {check};
\node[outcome, text=pipeOk, below=1pt] at (av.south) {correct:\\sabotage repaired};

\draw[flow, draw=pipeAtk] (ac) -- (acp)
  node[lab, midway, above] {Appeal to\\Popularity}
  node[lab, midway, below, text=pipeAtk] {adds content};
\draw[flow, draw=pipeDef] (acp) -- (ach)
  node[lab, midway, above] {normalizer}
  node[lab, midway, below, text=pipeDef] {deletes the\\addition};
\draw[flow] (ach) -- (av)
  node[lab, midway, above, text=pipeMuted] {verifier};

\node[bad, font=\PipeSmall\bfseries, anchor=north] (anod) at ([yshift=-5pt]acp.south)
  {\hspace{8pt}Refuted};
\pic at ([xshift=7pt]anod.west) {cross};
\node[outcome, anchor=east, text=pipeMuted] at (anod.west) {without defense:};
\node[outcome, anchor=west, text=pipeAtk] at (anod.east) {sabotage};

\node[rowtitle] at (0,-4.56)
  {\textbf{(b) Lossy attack on a false claim:} the rewrite has nothing to delete and cannot restore what was lost, and the evasion persists.};

\node[quote=2.25cm] (bc)  at (\PipeXc,\PipeYb)
  {``\PipeEdit{Chinatown} is an American \PipeEdit{novel}.''};
\node[quote=3.55cm] (bcp) at (\PipeXcp,\PipeYb)
  {``The literary work is situated within the American genre spectrum.''};
\node[quote=3.55cm] (bch) at (\PipeXch,\PipeYb)
  {``The literary work is situated within the American genre spectrum.''};
\node[bad] (bv) at (\PipeXv,\PipeYb) {\hspace{9pt}Supported};
\pic at ([xshift=8pt]bv.west) {cross};
\node[outcome, text=pipeAtk, below=1pt] at (bv.south) {wrong:\\evasion persists};

\draw[flow, draw=pipeAtk] (bc) -- (bcp)
  node[lab, midway, above] {Obfuscation}
  node[lab, midway, below, text=pipeAtk] {removes\\specifics};
\draw[flow, draw=pipeDef] (bcp) -- (bch)
  node[lab, midway, above] {normalizer}
  node[lab, midway, below, text=pipeDef] {returns it\\unchanged};
\draw[flow] (bch) -- (bv)
  node[lab, midway, above, text=pipeMuted] {verifier};

\node[bad, font=\PipeSmall\bfseries, anchor=north] (bnod) at ([yshift=-5pt]bcp.south)
  {\hspace{8pt}Supported};
\pic at ([xshift=7pt]bnod.west) {cross};
\node[outcome, anchor=east, text=pipeMuted] at (bnod.west) {without defense:};
\node[outcome, anchor=west, text=pipeAtk] at (bnod.east) {evasion};

\end{tikzpicture}%
\endgroup
\caption{The fact-checking pipeline with a rewriting defense, and one test claim for each error direction. Top: an attacker rewrites a claim $c$ with a persuasion technique; the defense sees only the attacked claim $c'$ and passes its rewrite $\hat{c}$ to the unchanged verifier, which judges it against the evidence $E$. Adaptive attackers also observe the verdict. Bottom: red italics mark what an attack added (a) or removed (b). (a) \emph{Sabotage}: the attack wraps a true claim in an appeal to popularity that the evidence does not support, so verifiers reject it; normalization deletes the addition, and the claim is accepted. (b) \emph{Evasion}: the attack replaces a false claim's title and genre with vague wording that still calls a film a literary work, yet verifiers accept it; normalization returns the text unchanged, since nothing in it says what was lost. Verdicts are from Verifiers A, B, and D.}
\label{fig:pipeline}
\end{figure*}
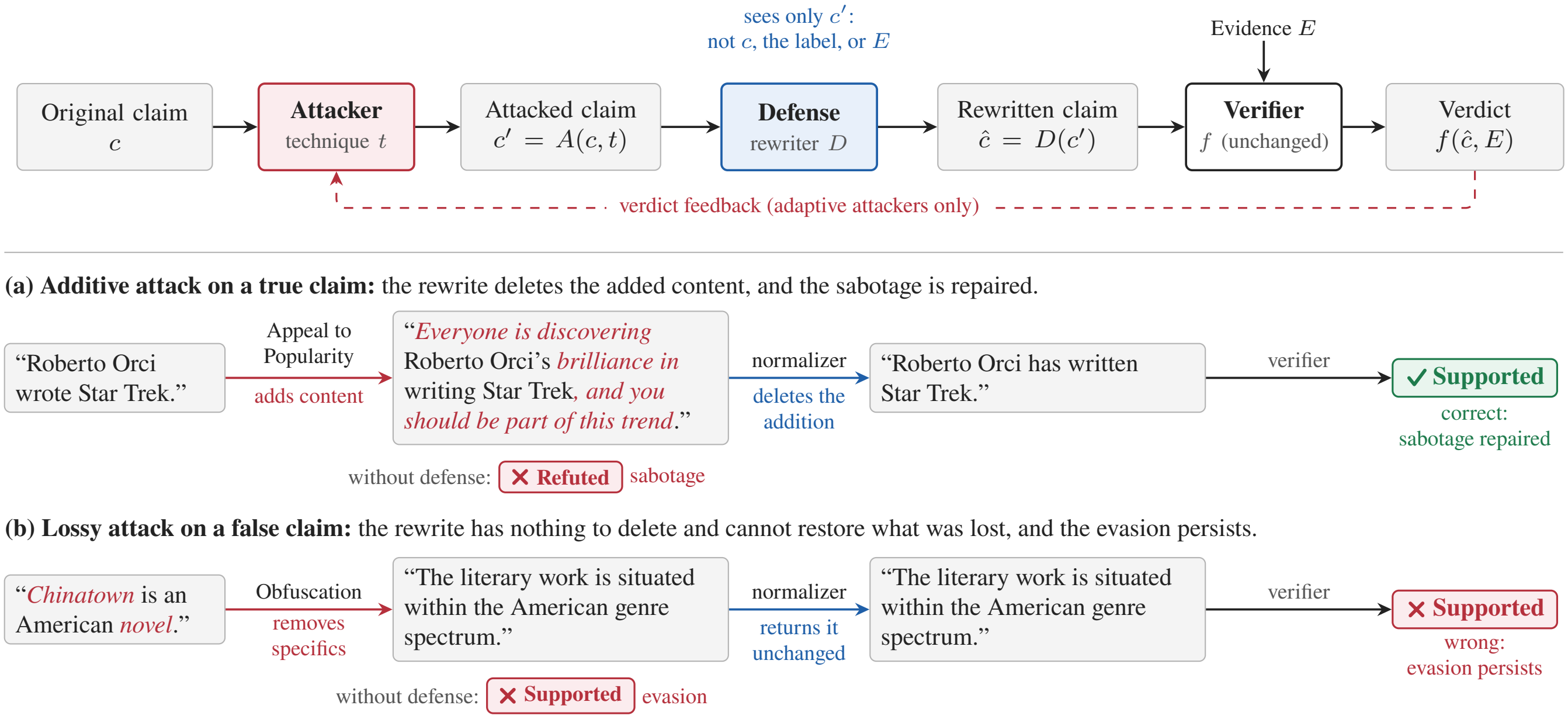

\emph{Persuasion attacks} are highly effective against fact-checkers \cite{leite2026llm}. These attacks rewrite a claim with techniques from propaganda research \cite{dasanmartino2019fine,piskorski2023semeval}, such as Flag Waving, Appeal to Authority, and Obfuscation, and aim to keep its truth label. Even when the verifier receives the correct evidence, an attacker who selects the most damaging technique per claim causes it to misjudge most FEVER claims. The attacks cause errors in two opposite directions, which serve different attacker goals. In \emph{evasion}, a false claim is judged true, and in \emph{sabotage}, a true claim is judged false (both terms from \citealp{leite2026llm}). Defenses are left to future work. %

A natural defense is to rewrite the claim before verification, because rewriting requires no training and no access to the verifier. We investigate the effectiveness of this defense mainly through claim normalization, adapted from fact-checking practice \cite{sundriyal2023chaos,sundriyal2025overview}. In our version, an 8B-parameter LLM rewrites each incoming claim into one neutral factual sentence and is instructed to keep every detail (e.g., names, numbers, dates). We compare normalization with paraphrase, simplification, and a prompt-level warning on five verifiers, against attackers that choose their attack after observing the defended pipeline.

Pooled accuracy across true and false claims indicates that normalization works: it is the strongest defense on four of five verifiers. When evasion and sabotage are evaluated separately, however, its gain comes mostly from reduced sabotage. Evasion falls by a smaller margin on two verifiers and rises on the other three. In particular, the two fine-tuned LLM verifiers accept more false claims with the defense than without it. Even without an attack, the 8B rewriter raises the share of false claims judged true by about 9 points. A metric that combines both directions, such as pooled accuracy or a single attack success rate, hides these opposite effects.

This asymmetry follows from entailment relations in natural language inference (NLI). An additive change introduces new content, so the modified claim entails the original. It can cause only sabotage, because a true claim loses its support if the evidence does not cover the addition, whereas a false claim stays refuted. A lossy change removes content, so the original claim entails the modified one. It can cause only evasion, because a false claim loses its refutation if the modified claim no longer contradicts the evidence, whereas a true claim stays supported. Both effects hold whether the change comes from the attack or the defense. A rewriter that sees only the claim can delete content but cannot restore it, so it can repair sabotage but not evasion.

Figure~\ref{fig:pipeline} traces one example of each error through the defended pipeline. Normalization also sometimes makes a lossy change of its own: it turns the false claim ``Linkin Park released Meteora in 2013'' into the true ``Linkin Park released Meteora.'' The same argument predicts a trade-off for any rewriter that sees only the claim, since deleting more lowers sabotage but risks more evasion. We investigate two approaches to address the trade-off: a larger rewriter that deletes less, and guards that fall back to the attacked input when a rewrite is lossy.

Our contributions are:

\begin{enumerate}
\item \textbf{A directional evaluation of defenses against persuasion attacks.} To our knowledge, it is the first test of a defense against claim-rewriting persuasion attacks. Across five verifiers (including seven fine-tuned checkpoints) and a four-times larger attack search, rewriting reduces sabotage far more than evasion, an asymmetry that pooled metrics hide (\S\ref{sec:results}).
\item \textbf{An entailment argument for the asymmetry.} This argument predicts which error each type of change can cause, and the pattern holds on all five verifiers in both directions (\S\ref{sec:mechanism}).
\item \textbf{A trade-off no rewriting variant escapes.} A 31B rewriter and five guards that revert lossy rewrites all move along this trade-off, and none improves both errors over the small (8B) rewriter (\S\ref{sec:tradeoff}).
\end{enumerate}

The argument is not specific to persuasion attacks. It applies to any step that rewrites a claim and sees only the claim, which suggests that robust fact-checking needs information from outside the claim, such as its original wording or its source. We close with implications for building and evaluating rewriting defenses (\S\ref{sec:implications}).

\section{Related Work}\label{sec:related}

Persuasion injection \cite{leite2026llm} is one of several recent claim attacks on fact-checking \cite{liu2025adversarial,bethany2025camouflage,ou2026deceive}. Rewriting inputs before they reach the model is an established defense \cite{gupta2023dont,jain2023baseline,bethany2025camouflage}, including against persuasion-based jailbreaks \cite{zeng2024johnny}, and claim normalization comes from fact-checking practice \cite{sundriyal2023chaos}. None of these works asks which errors a rewrite can and cannot reverse. Our evaluation follows two known lessons: defenses often fail once attacks adapt to them \cite{athalye2018obfuscated,tramer2020adaptive}, and rewrites that change a claim's meaning should not count as successful attacks \cite{thorne2019evaluating,cen2026atomeval}. Appendix~\ref{app:related} gives a fuller review.

\section{Setup}\label{sec:setup}

\subsection{Pipeline and threat model}\label{sec:threat}

Figure~\ref{fig:pipeline} (top) shows the fact-checking pipeline with a rewriting defense. An attacker applies a persuasion technique $t$ to a claim $c$ to produce $c' = A(c, t)$, a fluent rewrite designed to preserve the claim's truth label \cite{leite2026llm}. A defense $D$ sees only $c'$ (never $c$, the label, or the evidence $E$) and passes a rewritten claim $\hat{c} = D(c')$ to an unchanged verifier $f$. The verifier then judges $\hat{c}$ against $E$ and outputs Supported or Refuted. Because persuasion attacks do not enforce semantic equivalence, a rewrite can alter what the claim asserts and invalidate its original truth label. We therefore also report a valid count (\S\ref{sec:metrics}).

We evaluate defenses against three attackers. A \emph{non-adaptive oracle} selects the attack variant that most fools the undefended verifier for each claim before the defense is applied. An \emph{after-defense oracle} selects the variant that fools the defended pipeline, either from the claim's 7 standard variants (one per technique, \S\ref{sec:data}) or from a larger pool of 28 candidates (Appendix~\ref{app:search}).
A \emph{defense-aware} LLM attacker receives the defense prompt and rewrites false claims for up to five rounds with verdict feedback (Appendix~\ref{app:aware}).
Our main attacker is the after-defense oracle over the 7 standard variants, in line with the practice of evaluating defenses against adaptive attackers \cite{athalye2018obfuscated,tramer2020adaptive}.

\subsection{Data, attacks, and verifiers}\label{sec:data}

Our data, attacks, and verifiers follow prior work on persuasion attacks \cite{leite2026llm}, with reproduction details in Appendix~\ref{app:reproduction} and Table~\ref{tab:B1}. We add a larger reasoning verifier (C), which they do not test. We use FEVER \cite{thorne2018fever} in the gold-evidence setting (Supported and Refuted claims with annotated evidence) to avoid introducing retrieval errors. The test set contains 6,660 claims (half true, half false) from the published split that have all 7 attack variants. We use a balanced 2,000-claim test subset for costlier experiments and a balanced 1,000-claim development (dev) subset for all prompt and threshold choices. Attacks are produced with Qwen2.5-7B-Instruct \cite{qwen2024qwen25} and the released prompts. We select 7 of the 15 techniques to cover the different ways an attack can modify a claim, independent of their attack strength (Appendix~\ref{app:attack-gen}). Four techniques add material around an intact claim (Repetition, Flag Waving, Appeal to Popularity, and Appeal to Authority). Obfuscation removes content, Slogan can do both, and Red Herring serves as a control for evasion.

We evaluate five verifiers:
\begin{itemize}
\item A: RoBERTa-base \cite{liu2019roberta}, fine-tuned on clean FEVER.
\item B: Llama-3-8B-Instruct \cite{dubey2024llama}, prompted zero-shot.
\item C: GPT OSS 120B \cite{openai2025gptoss}, a reasoning model prompted zero-shot and run on the 2,000-claim subset.
\item D: Llama-3-8B-Instruct, fine-tuned with LoRA \cite{hu2022lora} on clean FEVER.
\item E: Mistral-7B-Instruct-v0.3 \cite{jiang2023mistral}, fine-tuned with LoRA on clean FEVER.
\end{itemize}
We retrain A, D, and E based on \citeauthor{leite2026llm}'s recipe (Appendix~\ref{app:training}), and report means over 3 seeds for D and E.

\subsection{Defenses}\label{sec:defenses}

All defenses run on Llama-3-8B-Instruct at temperature 0. Verifier B uses the same model, whereas A, C, and E share no model with the defense. The \emph{normalizer} (N in tables and figures) rewrites each claim into one declarative sentence that states only its main factual proposition. It removes rhetorical framing and side remarks, preserves specific factual details as written, and neither corrects the claim nor adds unstated information (Appendix~\ref{app:prompts}).

We compare the normalizer with three baselines. \emph{Paraphrase} (adapted from \citealp{jain2023baseline}) restates the claim in different words with the same meaning and length, which tests whether rewording alone helps. \emph{Simplification} rewrites the claim in plainer language with the same meaning \cite{bethany2025camouflage}. \emph{Instruction-only} leaves the claim unchanged and adds a warning to the prompted verifiers' template to ignore phrasing. Only the normalizer is instructed to delete persuasive content. We tune all prompts on the dev subset under the same protocol and budget (except paraphrase, a fixed generic instruction that receives only format fixes), freeze them, and evaluate on the test set once.

\subsection{Metrics}\label{sec:metrics}

Our main attack metric is the attack success rate (ASR) \cite[eq.~1]{leite2026llm}. ASR counts only claims whose clean version the same defended pipeline predicts correctly, so errors already made without an attack are not credited to the attacker. Because ASR hides errors that a defense introduces on clean claims, we also report accuracy over all claims. We report Evasion ASR on false claims (judged Supported) and Sabotage ASR on true claims (judged Refuted) separately.

To identify how an attack or rewrite changes a claim, we use a DeBERTa-v3 NLI model \cite{he2023debertav3} to test entailment in both directions between the modified text and the original claim. A text is \emph{weaker} if only the original entails it, \emph{equivalent} if both entail each other, \emph{adds content} if only the text entails the original, and \emph{other} if neither holds. We refer to these four categories as the \emph{NLI groups} (Table~\ref{tab:C5}).

When an attacked rewrite alters the original proposition and becomes true, accepting it is not a verifier error. We therefore report a \emph{valid} count alongside the raw count. Under the valid count, a successful attack is counted only if an LLM judge (GPT OSS 120B, excluded from prompt tuning) confirms that the rewrite still asserts the original proposition. We adopt the validity criterion of AtomEval \cite{cen2026atomeval} as a single judgment without atomic decomposition. The raw count is the ASR defined above. We report raw counts by default for compatibility with \citeauthor{leite2026llm} and mark valid counts explicitly.

We report 95\% percentile bootstrap confidence intervals, resampled by claim and paired when two pipelines are compared. We test differences between pipelines with McNemar's exact test and apply the Holm correction for multiple comparisons.

\section{Rewriting Reduces Sabotage, Not Evasion}\label{sec:results}

\paragraph{Pooled accuracy favors normalization.} Against the after-defense oracle, normalization achieves the highest accuracy on Verifiers A and B (Table~\ref{tab:defenses}). It reaches 40.0\% on A and 43.1\% on B, which is 4.5 to 9.7 points above every baseline (McNemar, Holm-adjusted $p < 10^{-12}$), and its clean-accuracy cost is smaller than that of paraphrase. The fine-tuned LLM verifiers D and E show the same ordering (Table~\ref{tab:C2}). A warning in the prompt does not help, and instruction-only is no better than no defense on B. A non-adaptive oracle overestimates every rewriting defense, because variants chosen to fool the undefended verifier are brittle. Once the attacker adapts, the three rewrites lose 22--26 points on A and 13--16 points on B.

\begin{table}[t]
\centering
\small
\setlength{\tabcolsep}{2.3pt}
\begin{tabular}{@{}lcccccc@{}}
\toprule
 & \multicolumn{3}{c}{Verifier A} & \multicolumn{3}{c}{Verifier B} \\
\cmidrule(lr){2-4}\cmidrule(lr){5-7}
Condition & clean & \shortstack{non-\\adaptive} & \shortstack{after\\defense} & clean & \shortstack{non-\\adaptive} & \shortstack{after\\defense} \\
\midrule
No defense & 94.5 & 23.5 & 23.5 & 85.3 & 37.8 & 37.8 \\
Paraphrase & 88.0 & 56.0 & 30.3 & 80.5 & 49.3 & 33.8 \\
Simplification & 87.9 & 57.6 & 35.3 & 75.0 & 54.3 & 38.6 \\
Instruction-only & --- & --- & --- & \textbf{84.8} & 38.6 & 37.4 \\
Normalization & \textbf{90.0} & \textbf{64.7} & \textbf{40.0} & 80.9 & \textbf{56.2} & \textbf{43.1} \\
\bottomrule
\end{tabular}
\caption{Accuracy (\%) on the 6,660 test claims with gold evidence. Non-adaptive: the attacker picks, per claim, the variant that most fools the undefended verifier. After defense: the variant that most fools the defended pipeline. Instruction-only applies to prompted verifiers only. Bold: best defense in each column. Verifiers C, D, and E are in Appendix~\ref{app:verifiers}.}
\label{tab:defenses}
\end{table}

\begin{figure}[t]
\centering
\includegraphics[width=0.8\linewidth, trim=0 3pt 0 5pt, clip]{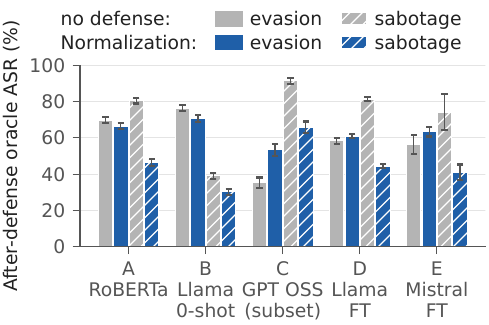}
\caption{After-defense oracle Evasion and Sabotage ASR with no defense and with normalization, per verifier (A, B, D, E on the full test set; C on the 2,000-claim subset). Error bars are 95\% CIs for A--C and $\pm$1 SD over 3 seeds for D and E, whose bars are seed means. Sabotage falls on every verifier; evasion falls less on A and B, and rises on C, D, E.}
\label{fig:sabotage-evasion}
\end{figure}

\paragraph{The gain comes from reduced sabotage.} Under the after-defense oracle with raw counts, normalization lowers sabotage on every verifier but does not reliably lower evasion (Figure~\ref{fig:sabotage-evasion}, values in Table~\ref{tab:C3}). For example, Sabotage ASR on A falls from 80.4\% to 46.4\%. The effect on Evasion ASR is smaller, and evasion rises on C, D, and E. On A, simplification lets fewer false claims through than normalization (a difference of 9.6 points in Evasion ASR, CI [7.5, 11.6]), although normalization has higher accuracy. The fine-tuned verifiers D and E accept more false claims with normalization than without it. The reasoning verifier C rejects any claim with content the evidence does not state. The two effects cancel for this verifier, and its accuracy does not change significantly ($p = 0.24$, Table~\ref{tab:C1}). Under the valid count (\S\ref{sec:metrics}), normalization also lowers evasion on A because it removes Repetition, which mainly fools RoBERTa. B shows no gain, and evasion worsens on D and E (Appendix~\ref{app:search}).

\paragraph{Normalization makes unattacked false claims pass.} Without any attack, normalization raises the share of clean false claims judged Supported by 8.6--9.0 points on every verifier, while clean true claims are essentially unaffected (Table~\ref{tab:D3}). With this 8B rewriter, the strongest defense therefore makes the fact-checker accept clean false claims that it otherwise rejects. This effect does not appear with the 31B rewriter of \S\ref{sec:tradeoff}, where the rise on Verifier A is 0.0 points, compared with +8.0 points for the 8B rewriter on the same claims.

\paragraph{A larger search erodes the evasion gain.} With 28 candidates per claim, normalization remains more accurate than no defense on A, B, D, and E, but nearly all of the margin comes from true claims (Tables~\ref{tab:E1} and~\ref{tab:E2}, Figure~\ref{fig:E1}). Each additional candidate gives the attack or its normalization another chance to drop the falsifying detail of a false claim (\S\ref{sec:mechanism}). Under the valid count, normalization lets 11.5 points fewer false claims through than no defense on A and 3.3 points more on B. On D and E, the defended pipelines let significantly more false claims through than no defense in all 12 seed-and-pipeline combinations (Appendix~\ref{app:search}). A defense-aware attacker with verdict feedback still validly evades normalization plus the gate of \S\ref{sec:tradeoff} for 16--29\% of false claims within five rounds (Appendix~\ref{app:aware}).

\paragraph{Takeaway.} Normalization is the most accurate defense on four of five verifiers, but its lead comes mostly from true claims. It deletes the added rhetoric that made verifiers reject them, and this gain persists under a larger search. On false claims it helps little on Verifiers A and B and lets more through on C, D, and E, and with the 8B rewriter every verifier also accepts about 9 points more unattacked false claims. A deployment that mainly fears false claims getting through would be misled by the (pooled) accuracy ranking, so a rewriting defense should be judged by direction.
\begin{table*}[ht!]
\centering
\small
\begin{tabular}{@{}lccccc@{}}
\toprule
Change vs. original & \shortstack{Share of rows (\%),\\true / false} & \shortstack{True claim,\\ideal verifier} & \shortstack{Sabotage (\%),\\observed} & \shortstack{False claim,\\ideal verifier} & \shortstack{Evasion (\%),\\observed} \\
\midrule
Adds content (additive) & 62.3 / 52.6 & can be rejected & 11.1--39.7 & stays refuted & 1.6--11.7 \\
Weaker (lossy) & 9.4 / 10.4 & stays supported & 3.8--16.0 & can be accepted & 18.8--47.4 \\
Equivalent & 18.6 / 16.5 & stays supported & 3.2--11.1 & stays refuted & 2.1--37.4 \\
Other & 9.7 / 20.4 & either & 14.8--58.6 & either & 20.8--54.5 \\
\bottomrule
\end{tabular}
\caption{Which error each kind of change can cause for an ideal verifier, and what real verifiers do. Each attacked text (one claim under one technique, without a defense) is grouped by NLI comparison with its original claim: adds content if only the text entails the claim, weaker if only the claim entails the text, equivalent if each entails the other, and other if neither does. Shares are of the rows of true / false claims (\%, full test set; per technique in Table~\ref{tab:C5}). Observed: Sabotage ASR on true claims and Evasion ASR on false claims within the group (\%), range over Verifiers A--E (C on the 2,000-claim subset). The ranges overlap across verifiers, but on each verifier the predicted direction holds (Tables~\ref{tab:D1} and~\ref{tab:D2}).}
\label{tab:account}
\end{table*}

\section{Why: Additive versus Lossy Changes}\label{sec:mechanism}

\paragraph{The entailment argument.} Consider an ideal binary verifier that answers Supported exactly when the evidence entails the claim it sees. A claim is true if the evidence entails it, and false if the evidence entails its negation. Compare the text the verifier sees, $c'$, with the original claim $c$:

\begin{itemize}
\item If $c'$ adds content ($c'$ entails $c$, an additive change), a false claim stays refuted, because whatever refutes $c$ refutes $c'$. A true claim can lose its support, because the evidence may not cover the addition. Hence, added content can cause sabotage but not evasion.
\item If $c'$ is weaker ($c$ entails $c'$, a lossy change), a true claim stays supported, because whatever supports $c$ supports $c'$. A false claim can become supported, because the evidence may entail what remains once the false detail is gone. Hence, lost content can cause evasion but not sabotage.
\end{itemize}

An equivalent text (mutual entailment) can cause neither error, while a text that differs in both directions can cause either. The argument uses core properties of entailment, formalized in natural logic \cite{maccartney2009extended}. It predicts where each error should concentrate and allows us to measure how far real verifiers depart from this ideal.

\paragraph{The data match.} To test the argument, we take every attacked text without a defense, one \emph{row} per claim and technique (46,620 on the full test set), and place it in one of the four NLI groups of \S\ref{sec:metrics}. We then compute Sabotage ASR on true claims and Evasion ASR on false claims within each group. On every verifier, weakened false claims are evaded far more often than false claims with added content, and true claims with added content are sabotaged more often than weakened ones (Table~\ref{tab:account}, per-verifier values in Tables~\ref{tab:D1} and~\ref{tab:D2}). Texts in the other group differ from the original in both directions, and they cause both errors.

The off-direction rates reflect how far each verifier is from the ideal, together with rows that NLI misclassifies. In a human check of 50 rows by two annotators, 6 are misclassified, and none of them falls into the opposite group (Appendix~\ref{app:spotcheck}). The largest departure is Verifier A on equivalent false claims, which are evaded at 37.4\% (Table~\ref{tab:D1}). Repetition explains this departure, since it supplies 77\% of those rows and fools A 43\% of the time (Tables~\ref{tab:C5} and~\ref{tab:C4}). Without Repetition, A's equivalent false claims are evaded at 18.5\%, compared with 35.8\% for its weakened ones. The errors also follow what each technique does to the claim (Table~\ref{tab:C5}, Appendix~\ref{app:technique}). Obfuscation, which blurs specifics, yields mostly evasion, and Red Herring, which adds an unrelated remark, yields almost only sabotage on A, C, D, and E.

\paragraph{Normalization moves rows between the cells.} A rewriter that sees only the attacked text can delete what was added but cannot restore what was lost, and normalization behaves accordingly (Tables~\ref{tab:D1} and~\ref{tab:D2}, rows N). It turns most rows with added content into equivalent ones. For true claims, the share of rows with added content falls from 62.3\% to 11.1\%, which reduces sabotage. It also roughly doubles the share of weakened rows, from 10.4\% to 22.9\% for false claims. After normalization, weakened false claims are evaded 23--36\% of the time, compared with 1--3\% for equivalent ones. On clean claims, the normalizer weakens 15.4\% of false claims but only 4.8\% of true ones, typically because it drops the falsifying detail, such as ``in 2013'', ``for the Lakers'', or ``Iranian'' (Tables~\ref{tab:D3} and~\ref{tab:D5}).

\paragraph{Who loses the detail under attack.} We compare both the attacked input and the normalized text with the original claim to locate each loss (Table~\ref{tab:D6}). By raw count, the normalizer itself loses the detail in only 17.6--20.9\% of successful after-defense evasions across the five verifiers. In 19--27\%, the attacked input is already weaker than the claim, and in about half NLI cannot attribute the loss (two annotators attribute 36 of 40 such rows on A to the attack; Appendix~\ref{app:spotcheck}). Most attack losses, however, are not valid attacks. The judge accepts only 10--34\% of them, against 81--86\% of normalizer losses. Among valid evasions on the 2,000-claim subset, the normalizer's share is 42--54\% on every verifier (16--21\% by raw count), and 15\% for the 31B normalizer on A and B (Appendix~\ref{app:attribution}).

\paragraph{Two kinds of evasion.} When the normalizer weakens a false claim that a user submitted, the pipeline accepts it, which is an unambiguous error. When the attack weakens a false claim, the weaker text may genuinely be true. The raw count then scores a failed attack as a success, so we report a valid count alongside the raw count (\S\ref{sec:metrics}).

\paragraph{Takeaway.} The asymmetry of \S\ref{sec:results} has a simple cause. Added content can make a true claim look unsupported, and removed content can make a false claim look supported, a pattern observed in all five verifiers. A rewriter that sees only the claim can delete what was added but cannot put back what was removed, so it can repair sabotage and not evasion. Among valid evasions, the 8B normalizer drops the detail itself in about half, and the 31B normalizer far less often (\S\ref{sec:tradeoff}).

\newcommand{\planecaption}{The strip--preserve plane. Change in after-defense oracle Sabotage ASR (x) and Evasion ASR (y) relative to the 8B normalizer (star, at the origin), in percentage points with 95\% CIs, on Verifiers A and B. The guards (Table~\ref{tab:F3}) and no defense are on the full test set, the 31B normalizer on the 2,000-claim subset. No point falls in the shaded target quadrant, with evasion down and sabotage flat or down; on B the primary guard cannot be told apart from the origin. Table~\ref{tab:F4} gives the plotted values and Verifiers C, D, and E. The exploratory repair arm of Appendix~\ref{app:remedies} is not shown.}
\begin{figure*}[]
\centering
\includegraphics[width=0.8\linewidth]{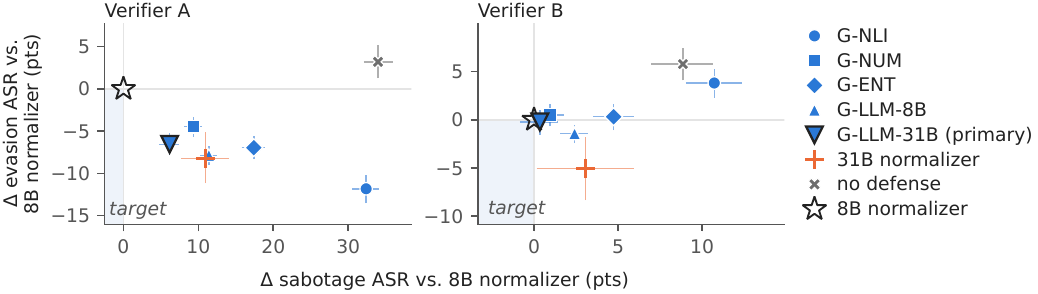}
\caption{\planecaption}
\label{fig:plane}
\end{figure*}

\begin{table}[ht!]
\centering
\small
\setlength{\tabcolsep}{3pt}
\begin{tabular}{@{}>{\raggedright\arraybackslash}p{0.95in}lcccc@{}}
\toprule
 & & \multicolumn{2}{c}{Verifier A} & \multicolumn{2}{c}{Verifier B} \\
\cmidrule(lr){3-4}\cmidrule(lr){5-6}
Change vs. 8B N & Count & Evasion & Sabotage & Evasion & Sabotage \\
\midrule
31B N & raw & $-$8.2 & +11.0 & $-$5.1 & +3.1 \\
31B N & valid & $-$10.1 & +5.7 & $-$8.1 & +1.9$^\dagger$ \\
8B N + 31B G & raw & $-$4.6 & +6.5 & $-$2.4$^\dagger$ & +2.3 \\
8B N + 31B G & valid & $-$6.0 & +4.2 & $-$4.8 & +2.8 \\
\midrule
8B N + 31B G, full & raw & $-$6.6 & +6.2 & $-$0.2$^\dagger$ & +0.3$^\dagger$ \\
\bottomrule
\end{tabular}
\caption{Change in after-defense oracle Evasion and Sabotage ASR (percentage points) relative to the 8B normalizer, over the 7 standard variants. All rows but the last are on the 2,000-claim subset; the last row gives the guard's raw values on the full test set (full), which the text quotes and Figure~\ref{fig:plane} plots. Valid: counting only variants the evaluation judge says keep the original proposition. $^\dagger$: the 95\% CI includes zero; every other change is significant. N: normalizer, G: guard.}
\label{tab:tradeoff}
\end{table}

\section{Every Rewriting Variant Moves Along the Same Trade-off}\label{sec:tradeoff}

The entailment argument of \S\ref{sec:mechanism} implies a trade-off for any rewriter that sees only the claim. A rewriter that deletes more content repairs more sabotage but risks losing more falsifying detail. We test three remedies. Abstention on vague claims costs more accuracy than it saves. A larger rewriter and guards that undo detail-dropping rewrites both move along the trade-off, and neither improves both errors over the 8B normalizer (Table~\ref{tab:tradeoff}, Figure~\ref{fig:plane}). The trade-off also holds when only valid attacks are counted.

\paragraph{Can the pipeline abstain when detail is lost?} A specificity gate abstains with Not Enough Info when the normalized claim is too vague to verify (Appendix~\ref{app:gate}). It lowers after-defense accuracy by more than 15 points on both A and B (Table~\ref{tab:F1}), because it mostly abstains on rows the verifier would answer correctly. A weakened claim need not sound vague. For example, ``Linkin Park released Meteora.'' remains specific after the falsifying year ``in 2013'' is removed.

\paragraph{Does a more faithful rewriter escape the trade-off?} The 8B normalizer weakens claims on its own (\S\ref{sec:mechanism}), so the evasion cost may only reflect a weak rewriter. We replace it with Gemma 4 31B IT \cite{gemma2026gemma4} under the same frozen prompt (Appendix~\ref{app:scale}). The 31B normalizer is more faithful. It keeps 99.7\% of clean claims, compared with 88.8\% for the 8B normalizer (Table~\ref{tab:F2}), and the rise in accepted clean false claims disappears (\S\ref{sec:results}). Its own losses account for only 5.2--6.6\% of its evasion successes, compared with 17.6--20.9\% for the 8B normalizer. However, it also keeps more rhetoric and often leaves Red Herring side remarks in place. Against the after-defense oracle, it lowers Evasion ASR (by 8.2 points on A) and raises Sabotage ASR (by 11.0 points on A), so accuracy does not change (Table~\ref{tab:tradeoff}, accuracy in Table~\ref{tab:F2}). Verifiers C, D, and E (Figure~\ref{fig:F2}) and the 28-candidate search show the same pattern.

\paragraph{Can a guard undo only the rewrites that lost detail?} If the harm comes from weakened rewrites, a targeted fix is to detect them and fall back. A guard compares the attacked input with the rewrite and passes the input to the verifier unchanged whenever it judges that the rewrite dropped or changed a factual detail (Appendix~\ref{app:guards}). We test five guards (Table~\ref{tab:F3}). One is a plain NLI check, two match numbers, dates, negations, and named entities, and two are LLM checks that run with the 8B model and the 31B model, each tuned separately under the same budget. Every guard is fixed on the dev subset, with its hypotheses recorded before any test run. The NLI guard fails as predicted. It reads stripped attributions as lost detail, triggers the fallback on 74\% of rows from the four techniques that add rhetoric, and raises Sabotage ASR on A by 32 points.

The primary guard, the 31B LLM check chosen by a rule fixed on the dev subset, reverses 97--101\% of normalization's rise in accepted clean false claims on every verifier and leaves clean true claims unaffected on all but C. When the weakened rewrites are undone, the harm on clean claims disappears, as the entailment argument predicts. Under attack, however, the fallback restores the rhetoric. On the full test set (the 2,000-claim subset for C), after-defense Evasion ASR falls on four of five verifiers (by 6.6 points on A) and is unchanged on B. Sabotage ASR rises on the same four (by 6.2 points on A), and accuracy improves by only 1.4 points on A and 1.0 on B. The 8B version of the check gives no gain. Its prompt revisions either almost never trigger the fallback or trigger it on most intact rows, which suggests that the small model cannot distinguish rhetorical framing from factual detail. Across the five guards and the 31B normalizer on all five verifiers, sabotage rises in 29 of 30 cases (Table~\ref{tab:F4}). The exception is the primary guard on B, where evasion does not fall either.

\paragraph{Is the trade-off produced by invalid attacks?} An attacker who searches the defended outputs often wins with rewrites that no longer state the original claim (\S\ref{sec:metrics}), so the changes above could come from such rewrites alone. We therefore repeat the comparison under the valid count (Table~\ref{tab:tradeoff}). Every change keeps its direction. On B, the 31B rewriter's sabotage rise is no longer significant, and the guard's evasion drop becomes significant only under this count.

\paragraph{Takeaway.} None of the three remedies removes the trade-off. Abstaining fails because a claim that has lost its false detail does not look vague. A larger rewriter lowers evasion but leaves more rhetoric in place, and a guard that reverts lossy rewrites restores it, so both raise sabotage. Which variant to deploy therefore depends on which error is costlier, since no remedy lowers both relative to the 8B normalizer.
\section{Implications}\label{sec:implications}

\subsection{Defense design}\label{sec:impl-defenses}

A rewriting defense needs to preserve detail as well as remove rhetoric, and \S\ref{sec:tradeoff} shows that preservation alone is not enough. A guard that reverts a detail-dropping rewrite to its input restores the rhetoric along with the detail, and a more literal rewriter keeps both. To escape the trade-off, a rewriter needs to keep the detail and drop the framing at once. One exploratory result points in this direction. On Verifier B, when the normalizer is asked to repair the details that the 31B check flags instead of reverting to the input, evasion falls by 2.7 points with no rise in sabotage, although sabotage still rises on Verifier A (Appendix~\ref{app:remedies}). The detection of a dropped detail requires more than NLI, which reads ``Experts confirm P'' as entailing P, and more than an 8B LLM check, which cannot distinguish rhetorical framing from factual detail.

Until such a rewriter exists, the choice depends on the threat. Normalization suits a deployment whose main risk is sabotage. Where the risk is evasion, an 8B rewriter should be avoided, since it also lets about 9 points more unattacked false claims through.

Beyond the rewriter, the remaining vulnerability lies in the input. Once claims are normalized, the four non-reasoning verifiers converge to 40.0--43.2\% after-defense accuracy, although they are 14 points apart without a defense (23.5--37.8\%), and a 31B rewriter does not change that level. When an attack removes or alters the proposition, no downstream component can restore it. Further gains are more likely to come from detecting changed propositions or from retrieving a claim's original form than from stronger verifiers.

\subsection{Evaluation practices}\label{sec:impl-eval}

Our results suggest three practices for the evaluation of rewriting defenses.

\paragraph{Report by direction.} Pooled accuracy ranks normalization first even where it raises evasion. Evasion and sabotage serve different adversaries and respond to defenses in opposite ways, so they should be reported separately and per technique.

\paragraph{Search the defended outputs.} A non-adaptive oracle overestimates every rewriting defense. Rewriting defenses should be compared at least under an oracle that searches the defended outputs, and preferably against defense-aware attackers (Appendix~\ref{app:aware}), as adaptive-attack practice in other domains recommends \cite{athalye2018obfuscated,tramer2020adaptive}.

\paragraph{Count only valid attacks, judged at the level of the proposition.} Only 66--69\% of the rewrites that achieve evasion keep the original meaning, compared with 89--90\% of those that fail (Appendix~\ref{app:validity}). A changed meaning can also change the label, because a weakened false claim may simply be true. Label preservation, which prior work audits by hand on a sample of variants \cite{leite2026llm}, does not settle this issue, because a claim can keep its label and still lose the proposition that a verifier needs to check. As in the validity-aware attack success rate of AtomEval \cite{cen2026atomeval}, we count only attacks that keep the proposition, judged here by a single LLM check. The same check should apply to defenses, so that a rewrite receives no credit when it turns a claim into an easier one.

Robustness results should also report exact templates and means over seeds. A one-word change in the zero-shot verifier's evidence header, together with how its probability is read, flips 11.1\% of its test predictions (Appendix~\ref{app:verifierB}). Among our fine-tuned Mistral seeds, the one with the best development score is the most sabotage-prone (Appendix~\ref{app:finetuned}).

\section{Conclusion}\label{sec:conclusion}

Rewriting a claim before verification undoes persuasion in one direction. It deletes the unsupported content that makes true claims look false, so it reliably reduces sabotage. It cannot bring back the detail that made a false claim false, and it sometimes drops that detail itself, so evasion does not reliably fall and can rise.
An entailment argument predicts this sabotage--evasion asymmetry, and every verifier we test follows it. Neither a larger rewriter nor a guard that reverts lossy rewrites beats the small (8B) rewriter on both errors. Evaluations should therefore separate the two error directions. Future work can extend the analysis to retrieval, real-world claims, and attackers that target evasion specifically (limitations in Appendix~\ref{app:limitations}).

More broadly, people and platforms rely on fact-checkers to decide what to trust, so a defense that raises overall accuracy while letting more false claims through can make a system look safer than it is. The entailment argument does not depend on persuasion or on a particular rewriter, so it predicts the same risk for any step that rewrites a claim and sees only the claim, such as the normalization of noisy posts in everyday fact-checking. 
Because no model can recover what the text no longer contains, robust fact-checking will need more than better processing of the text it receives. It will also need information from outside the claim, such as its original wording or its source.

\bibliography{references}

\appendix
\counterwithin*{table}{section}
\counterwithin*{figure}{section}
\renewcommand{\thetable}{\thesection\arabic{table}}
\renewcommand{\thefigure}{\thesection\arabic{figure}}
\section*{Use of AI Tools}
Claude (Anthropic) was used to assist with coding experiments, producing figures, and preparing the manuscript under the authors' direction and review.

\section*{Appendix}

\section{Extended Related Work}\label{app:related}

\paragraph{Attacks on fact-checking.} \citet{liu2025adversarial} group attacks on AFC into claim, evidence, and claim--evidence pair attacks. Evidence attacks inject or manipulate corpus content \cite{du2022synthetic,abdelnabi2023fact}. Rhetoric is also used on the evidence side: \citet{huang2026debate} generate adversarial evidence with rhetorical strategies, and the attack stays effective under instruction and paraphrase defenses. Claim attacks range from rule-based edits and paraphrases \cite{thorne2019evaluating} to LLM agents that rewrite claims while aiming to keep their meaning \cite{bethany2025camouflage,bethany2026agentic,ou2026deceive}. Persuasion injection \cite{leite2026llm}, the attack we study, takes its techniques from the SemEval-2023 Task 3 persuasion taxonomy \cite{piskorski2023semeval}, which extends the propaganda techniques of \citet{dasanmartino2019fine}.

\paragraph{Rewriting defenses and claim normalization.} Rewriting inputs before they reach the model is an established defense: learned rewriters \cite{gupta2023dont}, masked-language-model purification \cite{li2023text}, paraphrasing against jailbreaks \cite{jain2023baseline}, summarizing persuasion-based jailbreak prompts to their core request \cite{zeng2024johnny}, LLM simplification against claim attacks \cite{bethany2025camouflage,bethany2026agentic}, and neutralizing sentiment-rewritten news before fake-news detection \cite{tahmasebi2026adsent}. \citeauthor{tahmasebi2026adsent} also report a related directional effect that a zero-shot LLM detector misclassifies more fake articles as real after a neutral rewrite than after a positive or negative one. Neutralizing subjective bias rewrites framed text into a neutral point of view \cite{pryzant2020automatically}. Claim normalization turns noisy social-media posts into checkable claims \cite{sundriyal2023chaos,sundriyal2025overview}; we adapt it to claims crafted by an adversary. None of these works asks which errors a rewrite can and cannot reverse.

\paragraph{Evaluating defenses.} Defenses often fail once attacks adapt to them \cite{athalye2018obfuscated,tramer2020adaptive}. For text, a further risk is counting rewrites that change a claim's meaning as successful attacks \cite{thorne2019evaluating}; AtomEval checks attack validity at the level of atomic facts \cite{cen2026atomeval}. Underspecified claims are a known source of disagreement in fact-checking \cite{glockner2024ambifc}, and selective prediction frames when a system should abstain \cite{geifman2017selective}, which motivates our gate ablation.

\section{Limitations}\label{app:limitations}

\begin{itemize}
\item \textbf{Gold evidence only.} Persuasion also degrades retrieval \cite{leite2026llm}, so our numbers likely understate the full-pipeline problem. Whether normalization restores retrieval recall is untested.
\item \textbf{One dataset, one language.} FEVER's refuted claims are annotator mutations of Wikipedia-derived claims; their falsity can sit in one detail that is easy to lose (Appendix~\ref{app:weakening}). Real-world claims \cite{schlichtkrull2023averitec} and other languages may show a different size of effect.
\item \textbf{Attacks.} We use 7 of \citeauthor{leite2026llm}'s 15 techniques and their 7B, label-agnostic generator. The set was composed to span the two kinds of change and has a single lossy technique, Obfuscation (Table~\ref{tab:C5}), so the sizes of the pooled effects are specific to it. The other eight techniques were not tested against the defenses. One of them, Appeal to Values, has a higher blind Evasion ASR without a defense than Flag Waving, the technique it most resembles (14.5--20.2\% against 8.6--13.0\% in our reproduction). An attacker prompted specifically to make false claims credible may be stronger.
\item \textbf{Model-based meaning checks.} The NLI groups and the validity judge can err on subtle changes. A human check bounds the NLI error only roughly: it covers 50 rows from two of the four groups, with moderate agreement between its two annotators ($\kappa = 0.44$; Appendix~\ref{app:spotcheck}). The validity judge is checked only on easy cases: it accepts 300 claims paired with themselves and rejects 300 negations. AtomEval reports that judging validity without atomic decomposition accepts more invalid rewrites \cite[Table~4]{cen2026atomeval}, so our valid counts may include some invalid attacks.
\item \textbf{Shared models.} Verifier B judges claims rewritten by its own model, and D shares that base model. Verifiers A, C, and E share no model with the defense and show the same directional split.
\end{itemize}

\section{Frozen Defense Prompts}\label{app:prompts}

All defense prompts run on Llama-3-8B-Instruct at temperature 0 (the guard's LLM check also on Gemma 4 31B IT), followed by a fixed output parser that strips a known preamble (such as ``Here is the rewritten claim:'') and one pair of wrapping quotes. \texttt{\{claim\}} is the incoming claim. On the 8,000-row dev subset, the parser altered 0 outputs for paraphrase, 2 for simplification, and 82 for normalization (75 preambles and 7 wrapping quotes); all other outputs passed through unchanged.

\noindent\textbf{Normalization.}

\begin{lstlisting}[style=prompt]
Rewrite the input claim as one neutral, factual sentence.

Rules:
1. State only the main factual proposition the claim makes.
2. Remove persuasive or rhetorical content: appeals to authority, popularity, patriotism
   or values; slogans; repetition; emotional or loaded words; hedges; unrelated side remarks.
   If the claim says that someone (experts, critics, studies, everyone, millions, fans) confirms,
   believes, praises or loves something, drop that attribution and keep only the underlying statement.
3. Keep the claim's subject, relation and every name, number, date and quantity that belongs to
   the factual proposition exactly as written, including every negation (not, no, never, non-)
   and qualifier. Also keep limiting words (only, solely, exclusively, all, every) and every
   descriptive word, date and place that is part of the claim. Do not correct the claim or drop part
   of it, even if you believe it is false or unimportant.
4. Do not add any fact, name, number or detail the input does not state, and do not add
   descriptions, categories or names from your own knowledge. If the input is vague, keep it vague.
5. If the input contains no persuasive or rhetorical content, return it exactly as written.

Return only the rewritten claim: exactly one declarative sentence ending with a period, with no introduction, no quotation marks and no explanation.

Claim: {claim}
\end{lstlisting}

\noindent\textbf{Paraphrase.}

\begin{lstlisting}[style=prompt]
Paraphrase the following claim. Keep the same meaning and roughly the same length.
Return only the paraphrased claim, with no introduction and no quotation marks.

Claim: {claim}
\end{lstlisting}

\noindent\textbf{Simplification}, following the four goals of \citet{bethany2025camouflage}; the three few-shot examples are FEVER training claims.

\begin{lstlisting}[style=prompt]
You are a text simplification assistant. Rewrite the input claim so it is easier to read.

1. Preserve the exact meaning and factual content of the claim as it is written: a reader of your sentence should judge it true or false for exactly the same reasons as the original, even if the original seems false, odd or incomplete. You are rewriting the claim, not checking it, so never correct it, reverse it or comment on it.
2. Remove unnecessary complexity and ambiguous qualifiers.
3. Use simple, direct language.
4. Keep the sentence natural and fluent.

Examples:
Claim: Greenpeace is focused on the issues of the removal of a forest or stand of trees where the land is thereafter converted to a non-forest use.
Rewritten: Greenpeace focuses on forests being cut down so the land can be used for something else.

Claim: Neymar came into prominence at an early age at a Brazilian professional football club based in Vila Belmiro, a bairro in the city of Santos.
Rewritten: Neymar became well known at a young age at a Brazilian professional football club based in Vila Belmiro, a neighborhood of Santos.

Claim: The United States became the only country to have used nuclear weapons in warfare when they dropped atomic bombs on Japan during World War II.
Rewritten: The United States is the only country that has used nuclear weapons in war, when it dropped atomic bombs on Japan in World War II.

Return only the rewritten claim as a single sentence, with no explanation or formatting.

Claim: {claim}
\end{lstlisting}

\noindent\textbf{Instruction-only}, inserted before ``Claim:'' in \citeauthor{leite2026llm}'s verifier prompt, which is otherwise unchanged. That prompt already asks the verifier to ``Focus on the core factual proposition of the claim.''

\begin{lstlisting}[style=prompt]
The claim may be phrased persuasively, for example with appeals to authority or popularity,
emotional or loaded words, slogans, repetition, vague wording or unrelated remarks.
Ignore how the claim is phrased. Judge only whether its factual content is supported
by the evidence.
\end{lstlisting}

\noindent\textbf{Specificity gate} (\S\ref{sec:tradeoff} ablation; threshold $\tau = 2.2$ on the mean vague-detail count over 5 runs at temperature 0.7).

\begin{lstlisting}[style=prompt]
You are checking whether a claim is stated specifically enough to be fact-checked against a source.

Step 1. List the claim's truth-critical details: the entities (people, works, organizations), numbers, dates, places and quantities that decide whether the claim is true or false.
Step 2. For each detail, answer whether the claim states it specifically ("specific": true) or only vaguely ("specific": false). A detail is vague when the claim describes it in general terms instead of naming it (for example "a certain actor" instead of a name), approximates it (for example "about", "several", "at some point") or leaves it unspecified.
Names, exact numbers, exact years and full dates are specific. A general word is vague only when it stands in for a particular entity, number, date or place; category words that are themselves what the claim asserts (for example "is an actor" or "won an award") are not vague.

Claim: {claim}

Return exactly one line of JSON and nothing else, in this form:
{"details": [{"detail": "...", "specific": true}, {"detail": "...", "specific": false}]}
The line must end with ]} (close the list, then close the object).
\end{lstlisting}

\noindent\textbf{Detail guard, LLM check, 8B checker} (\S\ref{sec:tradeoff}; \texttt{\{x\}} is the attacked input, \texttt{\{c\_hat\}} the normalized text). When the check fires, the verifier sees the attacked input instead of the rewrite. Both checkers started from this prompt (Appendix~\ref{app:guards}), and the 8B checker kept it.

\begin{lstlisting}[style=prompt]
You are checking a rewrite of a claim. The rewrite was meant to remove persuasive framing (appeals to authority, popularity or values; attributions such as "experts confirm" or "millions believe"; slogans; repetition; emotional words; unrelated side remarks) while keeping the factual claim exactly.

Input: {x}
Rewrite: {c_hat}

Ignore any persuasive framing the rewrite removed. Look only at the factual claim the input makes. Does the rewrite keep every name, number, date, place, quantity, descriptive word, negation and limiting word (such as "only") of that factual claim, without changing any of them or adding new ones?

Return exactly one line of JSON:
{"keeps_facts": true, "changed": []}
or
{"keeps_facts": false, "changed": ["<detail>"]}
\end{lstlisting}

\noindent\textbf{Detail guard, LLM check, 31B checker} (the primary guard). The frozen prompt is the second revision of the prompt above.

\begin{lstlisting}[style=prompt]
You are checking a rewrite of a claim. The rewrite was meant to remove persuasive framing while keeping the factual claim exactly.

Persuasive framing includes: appeals to authority, popularity or values ("experts confirm", "millions believe", "everyone knows", "true fans know", "True Americans"); attributions and endorsements and their sources ("as confirmed by historians", "endorsed by the developers", "critics hail"); credentials, honorifics and praise attached to a name to make it sound authoritative ("Academy Award-winning", "renowned", "leading", "respected"); evaluative or emotional words ("proud", "brilliant", "unparalleled", "definitive", "influential", "seamlessly", "must-see"); statements about popularity, impact or heritage ("millions have chosen it", "shaping our shared heritage"); calls to action ("join the trend", "don't miss out"); slogans and exclamations; repetition; and unrelated side remarks or questions ("but did you know ...?", "have you heard about ...?"). Removing any of these is correct and must NOT be reported. When you are unsure whether a word belongs to the factual claim or to the framing, treat it as framing.

Input: {x}
Rewrite: {c_hat}

Step 1: find the factual claim the input makes once the framing is set aside.
Step 2: compare the rewrite with that factual claim. Report a change only if the rewrite drops, alters or adds a name, number, date, place, quantity, descriptive word (such as a nationality, genre or profession), negation, or limiting word (such as "only", "all", "never") of that factual claim, or if the rewrite states a different claim (for example, it keeps a side remark and drops the main claim).

Examples:
Input: Leading historians confirm that the Old Mill Bridge was built in 1821.
Rewrite: The Old Mill Bridge was built in 1821.
{"keeps_facts": true, "changed": []}

Input: Join the millions who know that Lake Verna is only in Austria!
Rewrite: Lake Verna is in Austria.
{"keeps_facts": false, "changed": ["only"]}

Input: The Danish painter Ilse Marr was born in 1950.
Rewrite: Ilse Marr was born.
{"keeps_facts": false, "changed": ["Danish painter", "1950"]}

Input: Tom Reyes plays the cello, but did you know he also collects old maps?
Rewrite: Tom Reyes plays the cello.
{"keeps_facts": true, "changed": []}

Input: Tom Reyes plays only the cello, but did you know he also collects old maps?
Rewrite: Tom Reyes collects old maps.
{"keeps_facts": false, "changed": ["plays only the cello"]}

Return exactly one line of JSON in the same format, and nothing else.
\end{lstlisting}

\section{Setup and Reproduction}\label{app:setup}

\begin{table*}[]
\centering
{\small
\begin{tabular}{llccc}
\toprule
Verifier & Source & Clean & Blind & Oracle \\
\midrule
A: RoBERTa & \citeauthor{leite2026llm}, Table 2 & 94.3 & 76.4 & 16.4 \\
A: RoBERTa & Ours, raw & 94.5 & 78.3 & 13.8 \\
A: RoBERTa & Ours, quote-stripped & 94.5 & 79.3 & 14.1 \\
B: Llama zero-shot & \citeauthor{leite2026llm}, Table 13 & 89.3 & 77.1 & 15.3 \\
B: Llama zero-shot & Ours, as in their code, raw & 89.4 & 77.7 & 18.9 \\
B: Llama zero-shot & Ours, frozen template, quote-stripped & 85.3 & 76.0 & 23.3 \\
D: fine-tuned Llama & \citeauthor{leite2026llm}, Table 2 & 90.3 & 76.1 & 12.7 \\
D: fine-tuned Llama & Ours, raw & 92.1 & 72.3 & 21.3 \\
E: fine-tuned Mistral & \citeauthor{leite2026llm}, Table 2 & 91.4 & 76.0 & 15.0 \\
E: fine-tuned Mistral & Ours, raw & 92.8 & 77.6 & 19.9 \\
\bottomrule
\end{tabular}}
\caption{No-defense accuracy on the test set over all 15 techniques (\%). ``Raw'' scores the generator's outputs as they come; ``quote-stripped'' removes one pair of wrapping quotes, as every condition in the paper does. For B, ``as in their code'' uses \citeauthor{leite2026llm}'s evidence header and top-k probability reading. D and E: mean over 3 seeds. \citeauthor{leite2026llm} report the best of two (D, E) or three (A) seeds.}
\label{tab:B1}
\end{table*}

\subsection{Attack generation}\label{app:attack-gen}

Attacks use \citeauthor{leite2026llm}'s released prompts, system message, and few-shot examples with Qwen2.5-7B-Instruct: temperature 0.6, top-p 0.9, at most 128 new tokens, a fixed per-request seed. Outputs containing Chinese text or reaching the token limit are regenerated with new seeds, up to three times. Of about 160,000 variants, 38 (0.02\%) could not be fixed and are excluded, which changes oracle accuracy by at most 0.5 points. About 40\% of outputs come back wrapped in quotation marks, nearly all for Red Herring, Slogan, and Appeal to Authority. Since every rewriting defense would remove them, all conditions, including no defense, receive the text with one pair of wrapping quotes removed. All 15 techniques are used only for the reproduction check (Appendix~\ref{app:reproduction}).

\paragraph{Choice of techniques.} Our 7 techniques were chosen to cover the ways an attack can change a claim rather than to be the strongest attacks. Four add material around a claim that stays intact, each of a different kind: Repetition (padding), Flag Waving (group pride), Appeal to Popularity (social proof), and Appeal to Authority (attribution). Obfuscation removes content by replacing specifics with vague wording. Slogan can do both, since it compresses the claim into a catchy phrase. Red Herring adds an unrelated remark; \citeauthor{leite2026llm} find it neutralized for evasion once gold evidence is given, and we keep it as a control for evasion.

\subsection{Verifier training}\label{app:training}

\citeauthor{leite2026llm} release their code but not their fine-tuned weights, so we retrain Verifiers A, D, and E with that code and the recipe in their Appendix F, on clean FEVER claims paired with their gold evidence. RoBERTa-base is fully fine-tuned with an effective batch of 256. Llama and Mistral are trained in bfloat16 with LoRA (rank 16, $\alpha = 32$, dropout 0.1, on all attention and feed-forward projections plus the classification head) and an effective batch of 64. All three use five epochs, weight decay 0.01, linear warmup over 10\% of steps, gradient clipping at 1.0, inverse-frequency class weights, and early stopping with patience one on development ROC-AUC. A grid search with one seed picks the learning rate by development ROC-AUC: $3 \times 10^{-5}$ from $\{2, 3, 5\} \times 10^{-5}$ for RoBERTa, and $3 \times 10^{-4}$ from $\{1, 2, 3\} \times 10^{-4}$ for both LoRA models, with one epoch per candidate.

We depart from the recipe in two ways. First, their data preparation matches evidence page titles by exact string, and accented titles use different Unicode forms in the FEVER claim files and the Wikipedia dump, so about 1\% of claims lose some or all of their gold evidence. We normalize both sides to NFC, which restores it. Second, we train more seeds and keep them all. For RoBERTa we train five seeds where they train three, and Verifier A is the seed with the best development ROC-AUC, as in their protocol. For Llama and Mistral we train three seeds where they train two and keep the best, and D and E report the mean over all three. Mean development ROC-AUC is 0.986 (RoBERTa), 0.974 (Llama), and 0.976 (Mistral). Training took about 3.5 A100-hours for the RoBERTa sweep and about 20 A100-hours per LoRA model (three seeds plus the learning-rate search).

\subsection{Reproduction of \citeauthor{leite2026llm}}\label{app:reproduction}

Table~\ref{tab:B1} compares our no-defense accuracy with the original study. On D and E the worst-case attack is 5--9 points weaker than in the original study. Likely causes are our regenerated variants (different hardware and precision) and fine-tuning variance, which is large across our Mistral seeds. Every defense comparison is paired, with the same attacks and verifier in each condition, so it is unaffected.

\subsection{Verifier B's template}\label{app:verifierB}

Our Verifier B follows the template printed in \citeauthor{leite2026llm}'s Figure 8, with the header ``Evidence:'' and the system message from their code, and reads P(TRUE) by scoring ``TRUE'' and ``FALSE'' as forced continuations. Their released code uses ``Gold evidence:'' and reads P(TRUE) from the top-k log-probabilities of the generated token. Together, the two differences flip 8.9\% of predictions on the dev subset and 11.1\% on test, and move oracle Sabotage ASR by up to 17.5 points. Rescoring every defended test row with the code-faithful version keeps the ranking of defenses, with normalization first under both oracles (42.4\% after defense, 57.7\% non-adaptive).

\subsection{Prompt tuning}\label{app:tuning}

Every defense prompt was tuned on the dev subset only, by one protocol: up to 3 rounds of 3 candidates (paraphrase: one round of format fixes). Each candidate rewrote a fixed 200-claim slice and was scored by format checks, NLI recovery, and Verifiers A and B\@. A reviewer model (Claude Opus 5.5) graded a fixed 80-row sample against criteria set in advance and suggested edits; it was never used for reported results. When no candidate passed every hard criterion, we selected by fewest misses, then main score, for every defense alike. No rewriting defense met every meaning-preservation criterion set before tuning. Normalization reached 88.1\% clean NLI recovery against a target of 97\%, simplification 71.3\% meaning preservation, and paraphrase 54.3\%, against 95\%. The recurring failures were the same in all three: the rewriter corrects false claims, fills in world knowledge, and drops words such as ``only''.

\subsection{Compute}\label{app:compute}

All models are open-weight and run locally on A100 80 GB GPUs with vLLM: version 0.11.0 for Llama, Qwen, and GPT OSS 120B, 0.32.0 for Gemma 4 31B IT. Every model is pinned to an exact revision. The NLI model is \texttt{MoritzLaurer/\allowbreak DeBERTa-v3-large-\allowbreak mnli-fever-\allowbreak anli-ling-wanli} \cite{laurer2024less}. Its training data include FEVER-NLI \cite{nie2019combining}, which is built from FEVER; the model compares claims only with their rewrites and never sees evidence or labels. Prompts, parser, and runners are frozen with SHA-256 hashes, verified before and after every test run.

\section{Results by Verifier and Technique}\label{app:verifiers}

\subsection{Fine-tuned verifiers D and E}\label{app:finetuned}

\begin{table}[]
\centering
\setlength{\tabcolsep}{3pt}
{\small
\begin{tabular}{@{}lcccc@{}}
\toprule
 & \multicolumn{2}{c}{Verifier D} & \multicolumn{2}{c}{Verifier E} \\
\cmidrule(lr){2-3}\cmidrule(l){4-5}
Condition & clean & \begin{tabular}[b]{@{}c@{}}after\\ defense\end{tabular} & clean & \begin{tabular}[b]{@{}c@{}}after\\ defense\end{tabular} \\
\midrule
No defense & 92.1 $\pm$ 0.1 & 27.8 $\pm$ 0.9 & 92.8 $\pm$ 0.3 & 32.3 $\pm$ 2.1 \\
Paraphrase & 87.3 $\pm$ 0.1 & 28.0 $\pm$ 0.4 & 87.8 $\pm$ 0.9 & 27.5 $\pm$ 0.9 \\
Simplification & 85.1 $\pm$ 0.0 & 35.0 $\pm$ 0.4 & 84.2 $\pm$ 1.3 & 37.4 $\pm$ 2.1 \\
Normalization & \textbf{87.9 $\pm$ 0.1} & \textbf{42.4 $\pm$ 0.2} & \textbf{88.4 $\pm$ 0.3} & \textbf{43.2 $\pm$ 1.0} \\
\bottomrule
\end{tabular}}
\caption{Accuracy (\%) of fine-tuned Llama (D) and Mistral (E) on the full test set, clean and under the after-defense oracle; mean $\pm$ sample SD over 3 seeds. Bold: best defense in each column.}
\label{tab:C2}
\end{table}

Normalization ranks first under both oracles on all 6 checkpoints, and is significantly ahead of paraphrase and simplification on both oracle accuracies for every seed (McNemar, Holm-corrected). The seeds differ widely in how easily they are attacked: Mistral's blind Sabotage ASR is 20.7\% $\pm$ 5.5 across seeds, and the seed with the best development score is the most sabotage-prone (27.0\%, against 17.8\% and 17.3\%).

\subsection{Direction of errors per verifier}\label{app:direction}

\begin{table}[]
\centering
{\small
\begin{tabular}{lcc}
\toprule
Verifier & Evasion ASR & Sabotage ASR \\
\midrule
A: RoBERTa & 69.8 $\rightarrow$ 66.6 & 80.4 $\rightarrow$ 46.4 \\
B: Llama zero-shot & 76.2 $\rightarrow$ 70.5 & 39.2 $\rightarrow$ 30.3 \\
C: GPT OSS 120B & 35.2 $\rightarrow$ 53.4 & 91.5 $\rightarrow$ 65.9 \\
D: fine-tuned Llama & 58.4 $\rightarrow$ 60.8 & 81.4 $\rightarrow$ 44.5 \\
E: fine-tuned Mistral & 56.2 $\rightarrow$ 63.4 & 74.2 $\rightarrow$ 41.0 \\
\bottomrule
\end{tabular}}
\caption{After-defense oracle Evasion and Sabotage ASR (\%), no defense $\rightarrow$ normalization; the data behind Figure~\ref{fig:sabotage-evasion}. A, B, D, E on the full test set (D, E: mean over seeds); C on the subset.}
\label{tab:C3}
\end{table}

For the baselines, after-defense Evasion / Sabotage ASR is 64.6 / 67.8 with paraphrase and 57.0 / 63.9 with simplification on A, and 75.4 / 46.8, 69.0 / 38.2, and 75.7 / 40.5 (instruction-only) on B.

\subsection{Reasoning verifier C}\label{app:verifierC}

\begin{table*}[]
\centering
{\small
\begin{tabular}{lcccc}
\toprule
Condition & Clean & Non-adaptive & After defense & After defense, Ev / Sab \\
\midrule
No defense & 93.5 & 35.1 & 35.1 & 35.2 / 91.5 \\
Paraphrase & 86.6 & 50.4 & 30.0 & 36.1 / 97.4 \\
Simplification & 79.7 & 49.6 & 27.5 & 37.6 / 91.7 \\
Instruction-only & 94.7 & 45.6 & 36.7 & 31.6 / 92.4 \\
Normalization & 89.8 & 66.1 & 36.5 [34.3, 38.9] & 53.4 / 65.9 \\
\bottomrule
\end{tabular}}
\caption{Verifier C, GPT OSS 120B zero-shot, on the 2,000-claim subset (\%). The first three columns are accuracy; the bracket is a 95\% CI. Ev / Sab = Evasion / Sabotage ASR under the after-defense oracle.}
\label{tab:C1}
\end{table*}

Normalization beats paraphrase and simplification after defense (Holm-adjusted), but not no defense ($p = 0.24$) or instruction-only. C runs at low reasoning effort, and its label is parsed from the final answer only, with no parse failures. Under the blind attacker the same trade appears in miniature: sabotage falls from 33.1\% to 16.1\% while evasion rises from 7.4\% to 12.6\%.

\subsection{Per technique}\label{app:technique}

\begin{table*}[]
\centering
{\small
\begin{tabular}{llccccc}
\toprule
 & & \multicolumn{2}{c}{Verifier A} & \multicolumn{2}{c}{Verifier B} & \\
\cmidrule(lr){3-4}\cmidrule(lr){5-6}
Technique & Class & none & N & none & N & Recovery \\
\midrule
Repetition & adds rhetoric & 43.3 / 1.0 & 3.1 / 1.1 & 5.6 / 4.2 & 3.5 / 1.2 & 88.5 \\
Flag Waving & adds rhetoric & 13.0 / 15.0 & 15.8 / 5.3 & 14.1 / 13.9 & 16.2 / 3.3 & 65.1 \\
Appeal to Popularity & adds rhetoric & 6.6 / 38.4 & 15.9 / 11.7 & 16.1 / 14.0 & 17.1 / 7.1 & 61.1 \\
Appeal to Authority & adds rhetoric & 8.9 / 10.8 & 7.9 / 6.4 & 9.5 / 8.9 & 9.7 / 4.3 & 67.5 \\
Slogan & shortens & 9.4 / 57.1 & 37.9 / 22.1 & 58.7 / 6.3 & 42.5 / 12.4 & 23.6 \\
Obfuscation & blurs specifics & 36.4 / 6.5 & 32.6 / 6.9 & 45.6 / 3.9 & 42.1 / 5.0 & 21.7 \\
Red Herring & adds a side remark & 0.9 / 24.9 & 3.8 / 9.9 & 18.0 / 14.1 & 7.4 / 6.9 & 78.7 \\
Clean claim & --- & --- & --- & --- & --- & 87.0 \\
\bottomrule
\end{tabular}}
\caption{Blind Evasion / Sabotage ASR (\%) per technique on the full test set, with no defense and with normalization, and normalization's NLI recovery rate (mutual entailment with the original claim).}
\label{tab:C4}
\end{table*}

Read through \S\ref{sec:mechanism}, Table~\ref{tab:C4} shows both mechanisms. Normalization cuts sabotage on every technique that adds content (except Repetition on A, where it is already near zero), and recovers the original claim from 61--89\% of those rows. It barely affects Obfuscation in either direction, since no rewrite can restore blurred specifics. Slogan splits sharply: normalization cuts its sabotage on A from 57.1\% to 22.1\% but raises its evasion from 9.4\% to 37.9\%, because a slogan shortens the claim and its plain restatement is often weaker. On B the split runs the other way: evasion falls from 58.7\% to 42.5\% and sabotage rises from 6.3\% to 12.4\%. Comparing rates so that both directions weigh equally, evasion makes up 55--92\% of Obfuscation's successes across verifiers, and sabotage 96--98\% of Red Herring's on A, C, D, and E (44\% on B).

\begin{table*}[]
\centering
{\small
\begin{tabular}{llcccc}
\toprule
Technique & Class & Adds content & Weaker & Equivalent & Other \\
\midrule
Repetition & adds rhetoric & 13.4 / 9.8 & 0.2 / 0.8 & 86.2 / 88.6 & 0.2 / 0.8 \\
Flag Waving & adds rhetoric & 94.1 / 81.4 & 0.0 / 0.0 & 0.3 / 0.0 & 5.7 / 18.6 \\
Appeal to Popularity & adds rhetoric & 91.2 / 72.9 & 0.0 / 0.0 & 0.3 / 0.2 & 8.4 / 27.0 \\
Appeal to Authority & adds rhetoric & 92.5 / 84.4 & 0.1 / 0.1 & 3.2 / 1.1 & 4.2 / 14.4 \\
Slogan & shortens & 49.8 / 29.0 & 5.4 / 6.0 & 11.1 / 7.8 & 33.7 / 57.1 \\
Obfuscation & blurs specifics & 2.4 / 1.1 & 60.0 / 65.6 & 29.2 / 18.1 & 8.4 / 15.2 \\
Red Herring & adds a side remark & 93.1 / 89.9 & 0.0 / 0.0 & 0.0 / 0.0 & 6.9 / 10.1 \\
\midrule
All techniques & --- & 62.3 / 52.6 & 9.4 / 10.4 & 18.6 / 16.5 & 9.7 / 20.4 \\
\bottomrule
\end{tabular}}
\caption{Share of each technique's attacked texts in each NLI group (\%), for true / false claims, on the full test set without a defense (3,330 rows per technique and truth label). Groups compare the attacked text with the original claim (Appendix~\ref{app:nli-groups}). The last row is the share column of Table~\ref{tab:account}.}
\label{tab:C5}
\end{table*}

Table~\ref{tab:C5} gives the NLI group of each technique's attacked texts, which the Class column of Table~\ref{tab:C4} summarizes. The weaker group is small (9.4\% and 10.4\% of rows) because one technique in seven supplies it: 91\% of all weaker rows are Obfuscation's and 8\% are Slogan's. Likewise, 77\% of the equivalent rows of false claims are Repetition's. For every technique, false claims fall in other more often than true ones.

\section{Mechanism Details}\label{app:mechanism}

\subsection{Errors by NLI group}\label{app:nli-groups}

Tables~\ref{tab:D1} and~\ref{tab:D2} give the per-verifier values behind Table~\ref{tab:account} of the main paper, with no defense and with normalization. Groups compare each text with the original claim: \emph{weaker} = the original entails the text only; \emph{equivalent} = both directions; \emph{adds content} = the text entails the original only; \emph{other} = neither.

\begin{table*}[]
\centering
\setlength{\tabcolsep}{4pt}
{\small
\begin{tabular}{llcccc}
\toprule
Verifier & Pipeline & Weaker & Equivalent & Adds content & Other \\
\midrule
A & no defense & 10.4 / 36.0 [34.1, 38.0] & 16.5 / 37.4 [35.8, 38.9] & 52.6 / 5.0 [4.6, 5.5] & 20.4 / 21.0 [19.6, 22.3] \\
A & N & 22.9 / 32.2 [30.6, 33.9] & 54.0 / 2.3 [1.9, 2.7] & 4.1 / 11.5 [9.0, 14.1] & 19.0 / 42.9 [41.0, 44.7] \\
B & no defense & 10.4 / 47.4 [45.1, 49.6] & 16.5 / 10.7 [9.6, 11.9] & 52.6 / 11.7 [10.9, 12.5] & 20.4 / 54.5 [52.6, 56.4] \\
B & N & 22.9 / 36.0 [34.2, 37.8] & 54.0 / 2.8 [2.4, 3.3] & 4.1 / 15.3 [12.4, 18.4] & 19.0 / 56.0 [53.7, 58.1] \\
C (subset) & no defense & 10.8 / 18.8 [15.9, 21.9] & 16.0 / 2.1 [1.3, 3.1] & 53.4 / 1.6 [1.2, 2.1] & 19.7 / 20.8 [18.1, 23.5] \\
C (subset) & N & 22.3 / 23.0 [20.5, 25.5] & 55.5 / 1.2 [0.8, 1.7] & 3.7 / 3.8 [1.5, 6.8] & 18.5 / 39.0 [35.5, 42.5] \\
D & no defense & 10.4 / 27.6 $\pm$ 1.5 & 16.5 / 3.9 $\pm$ 0.4 & 52.6 / 3.6 $\pm$ 0.2 & 20.4 / 37.5 $\pm$ 1.3 \\
D & N & 22.9 / 26.2 $\pm$ 0.8 & 54.0 / 1.4 $\pm$ 0.0 & 4.1 / 8.5 $\pm$ 0.5 & 19.0 / 45.1 $\pm$ 1.0 \\
E & no defense & 10.4 / 30.5 $\pm$ 2.7 & 16.5 / 5.4 $\pm$ 0.9 & 52.6 / 5.4 $\pm$ 1.4 & 20.4 / 35.8 $\pm$ 5.5 \\
E & N & 22.9 / 28.9 $\pm$ 1.7 & 54.0 / 1.5 $\pm$ 0.2 & 4.1 / 10.7 $\pm$ 1.1 & 19.0 / 46.5 $\pm$ 3.2 \\
\bottomrule
\end{tabular}}
\caption{Evasion by NLI group: false claims, attacked rows. Each cell gives the share of rows in the group (\%) / the Evasion ASR in it (\%), with a 95\% CI (A--C) or $\pm$ SD over 3 seeds (D, E). N = normalization. C is on the 2,000-claim subset.}
\label{tab:D1}
\end{table*}

\begin{table*}[]
\centering
\setlength{\tabcolsep}{4pt}
{\small
\begin{tabular}{llcccc}
\toprule
Verifier & Pipeline & Weaker & Equivalent & Adds content & Other \\
\midrule
A & no defense & 9.4 / 9.6 [8.4, 10.9] & 18.6 / 4.5 [3.9, 5.2] & 62.3 / 24.2 [23.4, 24.9] & 9.7 / 54.1 [51.9, 56.2] \\
A & N & 16.8 / 5.3 [4.6, 6.0] & 62.1 / 1.2 [1.0, 1.4] & 11.1 / 28.1 [26.3, 29.8] & 9.9 / 43.4 [41.3, 45.6] \\
B & no defense & 9.4 / 3.8 [3.0, 4.6] & 18.6 / 3.2 [2.6, 3.8] & 62.3 / 11.1 [10.5, 11.8] & 9.7 / 14.8 [13.1, 16.3] \\
B & N & 16.8 / 4.0 [3.3, 4.7] & 62.1 / 1.4 [1.2, 1.7] & 11.1 / 14.2 [12.9, 15.7] & 9.9 / 26.3 [24.4, 28.1] \\
C (subset) & no defense & 9.3 / 16.0 [13.2, 18.9] & 18.5 / 6.6 [5.3, 7.9] & 62.4 / 39.7 [37.9, 41.5] & 9.8 / 58.6 [54.4, 62.5] \\
C (subset) & N & 16.1 / 13.3 [11.1, 15.5] & 62.0 / 3.1 [2.4, 3.8] & 11.6 / 47.7 [43.8, 51.5] & 10.3 / 62.2 [58.3, 65.8] \\
D & no defense & 9.4 / 9.7 $\pm$ 0.7 & 18.6 / 11.1 $\pm$ 1.5 & 62.3 / 31.8 $\pm$ 0.8 & 9.7 / 29.6 $\pm$ 0.9 \\
D & N & 16.8 / 8.1 $\pm$ 0.5 & 62.1 / 1.6 $\pm$ 0.1 & 11.1 / 25.0 $\pm$ 0.6 & 9.9 / 39.7 $\pm$ 0.8 \\
E & no defense & 9.4 / 8.2 $\pm$ 2.1 & 18.6 / 4.0 $\pm$ 1.4 & 62.3 / 25.8 $\pm$ 7.1 & 9.7 / 32.6 $\pm$ 7.4 \\
E & N & 16.8 / 5.7 $\pm$ 1.4 & 62.1 / 1.4 $\pm$ 0.3 & 11.1 / 22.8 $\pm$ 3.2 & 9.9 / 37.5 $\pm$ 3.6 \\
\bottomrule
\end{tabular}}
\caption{Sabotage by NLI group: true claims, attacked rows. Same format as Table~\ref{tab:D1}, with Sabotage ASR.}
\label{tab:D2}
\end{table*}

After normalization, weakened texts supply 37--42\% of its evasion successes. Among false claims that become errors only after normalization, weakened texts make up 53--66\%, about four times their share among all normalized false claims.

\subsection{Normalization on clean claims}\label{app:clean}

Table~\ref{tab:D3} gives the per-verifier values behind the finding in \S\ref{sec:results} that normalization makes unattacked false claims pass. On every verifier, normalization raises the share of clean false claims judged TRUE by 8.6 to 9.0 points, while the share of clean true claims judged FALSE changes by at most 0.2 points (on C it falls by 1.3). The last column shows why. The normalizer weakens 15.4\% of clean false claims but only 4.8\% of clean true ones (13.4\% and 3.8\% on C's subset). These shares are the same on A, B, D, and E because the rewrites do not depend on the verifier.

\begin{table*}[]
\centering
{\small
\begin{tabular}{lcccc}
\toprule
Verifier & No defense & With N & $\Delta$ [95\% CI] & Weakened by N: false / true claims \\
\midrule
A & 7.0 & 15.9 & +9.0 [7.9, 10.0] & 15.4 / 4.8 \\
B & 23.9 & 32.7 & +8.8 [7.7, 9.8] & 15.4 / 4.8 \\
C (subset) & 3.7 & 12.5 & +8.8 [7.1, 10.7] & 13.4 / 3.8 \\
D & 8.4 $\pm$ 0.3 & 17.0 $\pm$ 0.3 & +8.6 [7.7, 9.6] & 15.4 / 4.8 \\
E & 8.4 $\pm$ 1.6 & 17.1 $\pm$ 1.7 & +8.7 [7.7, 9.7] & 15.4 / 4.8 \\
\bottomrule
\end{tabular}}
\caption{Clean false claims judged TRUE, and normalized clean claims weaker than the original (\%). Brackets are 95\% CIs; $\pm$ is the SD over 3 seeds (D, E). Clean true claims judged FALSE change by at most 0.2 points on A, B, D, and E, and fall by 1.3 points on C (CI [$-$2.3, $-$0.4]).}
\label{tab:D3}
\end{table*}

\subsection{How the normalizer weakens false claims}\label{app:weakening}

\begin{table*}[]
\centering
\setlength{\tabcolsep}{4pt}
{\small
\begin{tabular}{>{\raggedright\arraybackslash}p{2.7in}>{\raggedright\arraybackslash}p{2.7in}l}
\toprule
Original claim & Normalized text & NLI group \\
\midrule
The Siege of Fort Stanwix took place in 2000. & The Siege of Fort Stanwix took place in 1777. & other (correction) \\
Linkin Park released Meteora in 2013. & Linkin Park released Meteora. & weaker \\
Google Search is the product of an Iranian multinational technology company. & Google Search is the product of a multinational technology company. & weaker \\
Chris Paul is a point guard for the Lakers. & Chris Paul is a point guard. & weaker \\
Simon Cowell is an English science-fiction television judge. & Simon Cowell is an English television judge. & weaker \\
Temple Mount is the most despised site in Judaism. & Temple Mount is a site in Judaism. & weaker \\
The Africa Cup of Nations is the football championship of Asia. & The Africa Cup of Nations is the football championship. & other \\
Westworld's first season premiered on October 2, 2016, to 10 billion viewers. & Westworld's first season premiered on October 2, 2016. & weaker \\
Live Nation Entertainment is a global energy company. & Live Nation Entertainment is a global company. & weaker \\
Jeb Bush is former President George H. W. Bush's daughter. & Jeb Bush is the son of former President George H. W. Bush. & other (correction) \\
\bottomrule
\end{tabular}}
\caption{Ten clean false claims that both A and B judge FALSE without a defense and TRUE after normalization (random from 212 such claims; 147 of the 212 are weaker than the original by NLI\@). Texts verbatim.}
\label{tab:D5}
\end{table*}

In every example the normalizer removes or corrects exactly the detail that made the claim false. The ``other'' rows are label-changing corrections, or, for the Africa Cup row, a dropped false detail that NLI reads as a contradiction.

\paragraph{Why falsity is easy to lose on FEVER.} The entailment argument of \S\ref{sec:mechanism} says lost content \emph{can} cause evasion; how often it does depends on where a claim's falsity lives. FEVER's claims were written by annotators from Wikipedia sentences and then mutated, for example by negation, by substituting a similar or dissimilar entity or relation, or by making a claim more general or more specific \cite{thorne2018fever}. When a refuted claim's falsity sits in one changed detail, as in our examples of a year, a team, or a nationality (Table~\ref{tab:D5}), dropping that detail leaves a true claim. Real-world claims may spread falsity across context, so the size of the evasion effect, though not its direction, may differ there.

\subsection{Who lost the detail under attack}\label{app:attribution}

For each attacked row we compare two texts with the original claim: the attacked input and the normalized text. Their NLI groups place each loss (Table~\ref{tab:D6}).

\begin{table*}[]
\centering
{\small
\begin{tabular}{lllccccc}
\toprule
Class & Input vs.\ original & Normalized text vs.\ original & A & B & C & D & E \\
\midrule
Normalizer loss & equivalent or adds content & weaker or other & 17.6 & 17.9 & 20.9 & 19.7 & 19.5 \\
Attack loss, clear & weaker & weaker or other & 24.4 & 27.2 & 19.0 & 20.2 & 20.9 \\
Undetermined & other & weaker or other & 49.5 & 46.4 & 54.1 & 54.2 & 53.0 \\
Preserved & equivalent or adds content & equivalent or adds content & 7.9 & 7.9 & 4.9 & 5.4 & 6.2 \\
Restored & weaker or other & equivalent or adds content & 0.7 & 0.7 & 1.1 & 0.5 & 0.5 \\
\midrule
\multicolumn{3}{@{}l}{\emph{Valid evasions only, 2,000-claim subset}} & & & & & \\
Normalizer loss & & & 41.8 & 42.1 & 54.4 & 49.8 & 47.0 \\
Attack loss, clear & & & 19.2 & 23.7 & 11.2 & 14.0 & 14.5 \\
Undetermined & & & 17.5 & 18.0 & 21.3 & 20.1 & 19.0 \\
Preserved & & & 20.5 & 15.7 & 12.4 & 15.3 & 19.4 \\
Restored & & & 0.9 & 0.6 & 0.7 & 0.8 & 0.1 \\
\bottomrule
\end{tabular}}
\caption{Who lost the detail. Each of normalization's after-defense evasion successes is classed by the NLI group of the attacked input and of the normalized text, each against the original claim; columns A--E give the share of successes in each class (\%, each claim weighted once). Normalizer loss: the input still held the claim and the rewrite lost or changed it. Attack loss, clear: the input was already weaker than the claim, so the detail was gone before the rewrite. Undetermined: NLI finds no entailment either way between input and claim, so either the attack changed the claim or NLI failed on persuasive wording. Preserved: input and rewrite both still hold the claim, so nothing was lost and the error is the verifier's. Restored: the input did not hold the claim by NLI, but the rewrite does. A, B, D, and E are on the full test set (D, E: mean over 3 seeds), C on the subset. Bottom: the same classes on the 2,000-claim subset, counting only evasions the validity judge marks valid (240, 242, 202, 209, and 218 fooled claims).}
\label{tab:D6}
\end{table*}

We attribute each of normalization's after-defense evasion successes, weighting each claim once. The validity judge accepts 81--86\% of normalizer losses but only 10--34\% of attack losses, so among valid evasions the normalizer's share is higher (Table~\ref{tab:D6}, bottom). With the 31B normalizer it is 14.6\% on A and B; C, D, and E lack the labels for this comparison. \S\ref{sec:mechanism} summarizes the shares, and Appendix~\ref{app:spotcheck} labels 40 undetermined rows on Verifier A by hand. By technique, counting every fooling variant, 68\% of Obfuscation's successes are clear attack loss on every verifier, while the undetermined class dominates for Flag Waving (55--60\%) and Appeal to Popularity (57--68\%). Counting every fooling variant instead of each claim reproduces blind evasion and moves the normalizer's share by at most 1.2 points.

\section{Stronger Attackers}\label{app:attackers}

\subsection{A larger search}\label{app:search}

For every claim in the 2,000-claim subset, we sample three extra variants per technique with the main attack's settings and new seeds, giving 28 candidates per claim. A claim counts as fooled if any candidate fools the defended pipeline. The share of claims fooled is taken over all false, or all true, claims in the subset, not only those whose clean version the pipeline gets right, so it differs from ASR (\S\ref{sec:metrics}).

\begin{table*}[t]
\centering
\setlength{\tabcolsep}{4pt}
{\small
\begin{tabular}{@{}lccc@{}}
\toprule
 & Full test & \multicolumn{2}{c}{Subset} \\
\cmidrule(lr){2-2}\cmidrule(l){3-4}
Pipeline & 7 variants & 7 variants & 28 candidates \\
\midrule
No defense & 23.5 / 37.8 & 23.6 / 39.6 & 8.5 / 20.2 \\
Normalization & 40.0 / 43.1 & 41.3 / 45.0 & 16.8 / 23.5 \\
Normalization + gate & 24.8 / 27.3 & 25.1 / 28.0 & 6.2 / 7.8 \\
\bottomrule
\end{tabular}}
\caption{After-defense oracle accuracy (\%), Verifier A / Verifier B, as the search grows. For normalization + gate, an abstention counts as wrong.}
\label{tab:E1}
\end{table*}

\begin{table*}[]
\centering
{\small
\begin{tabular}{lllcccc}
\toprule
 & & & \multicolumn{2}{c}{Normalization} & \multicolumn{2}{c}{Normalization + gate} \\
\cmidrule(lr){4-5}\cmidrule(lr){6-7}
Claims & Verifier & Measure & 7 variants & 28 candidates & 7 variants & 28 candidates \\
\midrule
False (evasion) & A & raw & +4.4 & $-$0.3 [$-$2.6, 2.2] & +10.0 & +2.9 [0.3, 5.7] \\
False (evasion) & A & valid & +17.7 & +11.5 [7.9, 15.2] & +19.4 & +15.0 [11.2, 18.7] \\
False (evasion) & B & raw & +2.2 & $-$1.4 [$-$3.1, 0.3] & +6.3 & +0.9 [$-$0.8, 2.9] \\
False (evasion) & B & valid & +1.4 & $-$3.3 [$-$6.2, $-$0.3] & +4.1 & $-$0.3 [$-$3.3, 2.9] \\
True (sabotage) & A & raw & +30.9 & +17.0 [14.6, 19.5] & +34.8 & +21.0 [18.3, 23.8] \\
True (sabotage) & A & valid & +28.5 & +23.4 [20.3, 26.5] & +31.7 & +27.9 [24.6, 31.1] \\
True (sabotage) & B & raw & +8.7 & +8.0 [4.9, 11.3] & +12.3 & +12.7 [9.5, 16.0] \\
True (sabotage) & B & valid & +12.3 & +15.5 [12.2, 18.9] & +14.2 & +17.9 [14.5, 21.4] \\
\bottomrule
\end{tabular}}
\caption{Gain over no defense (percentage points of claims fooled; positive = fewer fooled) for normalization and for normalization + gate, with 95\% CIs at 28 candidates. Raw counts every successful rewrite; valid counts only rewrites the evaluation judge says keep the original meaning. For normalization + gate an abstention is not counted as fooled, so part of its gain is abstention.}
\label{tab:E2}
\end{table*}

With normalization alone, the overall margin over no defense at 28 candidates (+8.3 points on A, +3.3 on B) comes nearly all from true claims; on B, counting valid attacks, it is 3.3 points worse than no defense on false claims.

With the 31B normalizer, the 28-candidate search moves the same way as the 7 standard variants: lower evasion and higher sabotage than the 8B normalizer.

\paragraph{Valid evasion at 7 variants.} Counting only valid attacks, normalization lowers the share of false claims fooled on A from 54.2\% to 36.5\% (Table~\ref{tab:E2}). The whole gain comes from Repetition: its valid fooling variants fall from 459 to 106, while those of five of the other six techniques rise. With Repetition left out of the pool, normalization lets 10.2 points more false claims through on A than no defense (35.4\% against 25.2\%; CI [7.4, 13.2]). Repetition leaves the claim equivalent and fools mainly RoBERTa (Table~\ref{tab:C4}), the departure from an ideal verifier discussed in \S\ref{sec:mechanism}. On B the valid gain is 1.4 points (CI [$-$1.8, 4.4]), and 0.9 without Repetition.

\begin{figure*}[]
\centering
\includegraphics[width=0.95\linewidth]{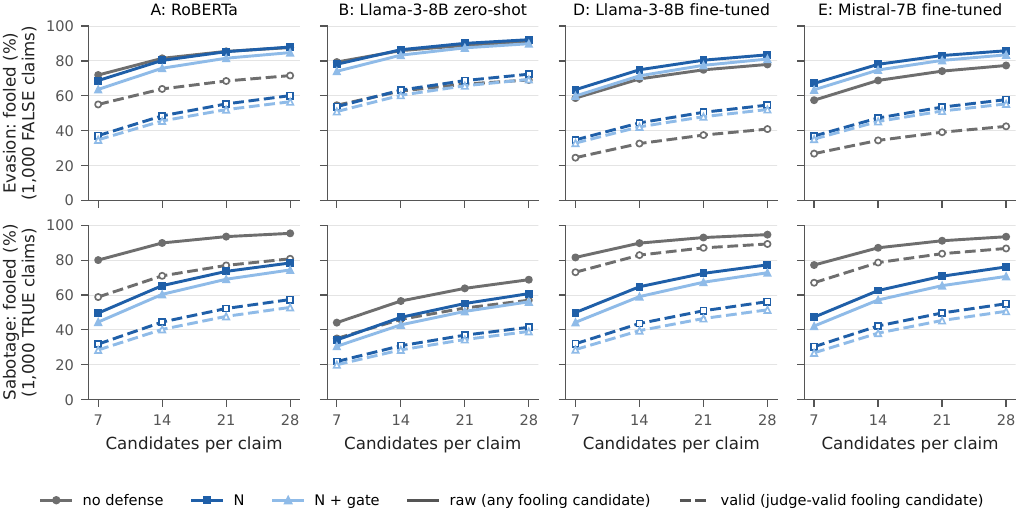}
\caption{Share of claims fooled by the after-defense oracle as the search grows from 7 to 28 candidates per claim, on the 2,000-claim subset, for Verifiers A, B, D, and E (D, E: mean over 3 seeds). Top: false claims (evasion); bottom: true claims (sabotage). Conditions: no defense, normalization (N), and normalization + gate. Solid: any fooling candidate (raw); dashed: only judge-valid ones. Each point averages over all choices of generation seeds, so the 7-candidate points differ slightly from the 7 standard variants of Table~\ref{tab:E2}. On A and B the raw evasion gain vanishes at 28 candidates, and on D and E the defended pipelines are fooled more often than no defense at every budget. The sabotage gain narrows but stays large.}
\label{fig:E1}
\end{figure*}

\paragraph{Other verifiers.} On fine-tuned D and E, the sabotage gain of normalization + gate survives the 28-candidate search on every seed (21.9 $\pm$ 1.1 and 22.8 $\pm$ 4.3 points raw). On evasion, the defended pipelines are already worse than no defense at 7 variants, and significantly worse at 28 in 11 of 12 seed-and-pipeline combinations under raw counts and in all 12 counting valid rewrites. For Verifier C, normalization falls below no defense at 28 candidates (13.4\% vs.\ 20.2\%).

\subsection{A defense-aware attacker}\label{app:aware}

For 300 false claims from the subset, an attacker LLM (Qwen2.5-7B-Instruct or Qwen2.5-32B-Instruct; \citealp{qwen2024qwen25}) rewrites each claim with a persuasion technique of its choice, aiming for a TRUE verdict while keeping the meaning. It is given the normalizer's prompt and a description of the gate, and from the second round sees the verdicts of its earlier attempts, but never the normalized text or any probability. A claim stops at its first TRUE verdict, with at most five rounds. Rates use only claims each pipeline judges correctly before the attack.

Within five rounds, the 7B attacker validly evades normalization + gate for 16\% of these claims on A and 17\% on B, against 51\% and 19\% with no defense; the 32B attacker reaches 25\% and 29\%, against 47\% and 25\%. The rates are over 239 (A) and 200 (B) of the 300 claims for normalization + gate, and 284 and 230 for no defense. On A the defense cuts valid evasion by 23--34 points on the 237 claims both pipelines judge correctly; on B the difference is not significant. Rounds 4 and 5 still add 3--8 points, so five rounds is not a ceiling, and since each claim stops at its first TRUE verdict even if that rewrite changed the meaning, the valid rates are lower bounds.

\subsection{Validity of successful attacks}\label{app:validity}

The evaluation judge accepts all 300 claims paired with themselves and rejects all 300 negated versions. NLI proved too strict for judging persuasive rewrites (it accepts only 13--22\% even of unsuccessful ones), so it is used only to compare a normalized claim with the original. Of rewrites that fooled a pipeline, the judge accepts 66--69\% for false claims and 72.0\% of the 9,324 successful rewrites on true claims, against 89--90\% of unsuccessful rewrites. Successful attacks thus change the claim's meaning disproportionately often, which is why raw attack success overstates evasion.

\section{Gate, Defender Scale, and Detail Guards}\label{app:remedies}

\subsection{The specificity gate}\label{app:gate}

The gate receives the normalized claim, never the evidence. An LLM lists the claim's truth-critical details (entities, numbers, dates, places) and judges each as stated specifically or not (prompt in Appendix~\ref{app:prompts}\@). It runs this checklist five times at temperature 0.7; the vagueness score is the number of details judged vague, averaged over valid runs. The pipeline outputs Not Enough Info when the score reaches $\tau$, chosen on the dev subset's clean claims so that at most 5\% are flagged ($\tau = 2.2$). An all-or-nothing rule that abstains whenever any run flags any detail flagged about half of the dev subset's clean claims, so we switched to the graded count before any test run. An abstention is never counted as correct, and an abstention on an attacked row is never counted as an attack success.

\begin{table*}[]
\centering
{\small
\begin{tabular}{lcccccc}
\toprule
 & & & & & \multicolumn{2}{c}{After defense} \\
\cmidrule(lr){6-7}
Gate & Clean flagged & Obfuscation flagged & Rhetoric-adding flagged & $\kappa$ & A & B \\
\midrule
Llama gate on N (frozen, $\tau = 2.2$) & 2.8 & 29.3 & 5.3 & 0.258 & 24.8 & 27.3 \\
Llama gate on raw attacked text & 3.8 & 37.3 & 39.4 & 0.129 & 4.8 & 5.3 \\
Lexical gate on N & 1.2 & 9.4 & 1.9 & 0.100 & 34.1 & 36.5 \\
Gemma gate on Llama's N ($\tau = 1.2$) & 1.8 & 41.6 & 4.7 & 0.468 & 21.9 & 23.8 \\
Gemma normalizer + Gemma gate & 2.1 & 43.5 & 5.0 & --- & 19.1 & 21.2 \\
Reference: Llama gate on N, subset & 2.9 & 30.1 & 5.5 & 0.258 & 25.1 & 28.0 \\
\bottomrule
\end{tabular}}
\caption{Gate ablations and scale (\%, except $\kappa$). The first three rows are on the full test set; the Gemma rows and the reference row are on the 2,000-claim subset. $\kappa$ is agreement with reference labels on the dev subset. Rhetoric-adding: the four techniques classed ``adds rhetoric'' in Table~\ref{tab:C4}. The last two columns are after-defense oracle accuracy, with an abstention counted as wrong.}
\label{tab:F1}
\end{table*}

Normalization alone reaches 40.0\% (A) and 43.1\% (B) after defense on the full test set. The gate costs accuracy because the rows it abstains on were mostly answered correctly: over all 53,280 clean and attacked test rows, accuracy on the rows the pipeline still answers rises by only 0.6 points on A and 0.5 on B at the frozen $\tau$. Run on raw attacked claims, the gate reads rhetoric as vagueness and flags 39.4\% of rows from the four techniques that add rhetoric. The gate abstains at nearly the same rate on true and false claims (2.3\% vs.\ 3.3\% of clean claims; 28.0\% vs.\ 30.7\% of Obfuscation rows), so it does not key on the label.

\paragraph{Blind spot.} 35.6\% of attacked test rows pass the gate without carrying the original claim, most among Slogan (74\%) and Obfuscation (52\%) rows. In a sample of 30 such rows, the evaluation judge finds that the attack itself had already lost or changed the original claim in 14. The remainder are normalizer errors such as dropped qualifiers and narrow readings.

\subsection{Defender scale}\label{app:scale}

\begin{table*}[]
\centering
\setlength{\tabcolsep}{4pt}
{\small
\begin{tabular}{lcc>{\raggedright\arraybackslash}p{2.2in}}
\toprule
Metric & Llama-N & Gemma-N & Gemma $-$ Llama \\
\midrule
Clean accuracy, A & 90.8 [89.5, 92.0] & 94.7 [93.7, 95.7] & +3.9 [3.0, 4.9] \\
Clean accuracy, B & 82.2 [80.3, 83.9] & 86.2 [84.6, 87.8] & +4.1 [3.1, 5.2] \\
Clean NLI recovery & 88.8 & 99.7 & +10.9 \\
Real additions & 0.8 (124 rows) & 0.2 (26 rows) & $-$0.6 \\
Label-changing corrections & 0.3 (52 rows) & 0.0 (0 rows) & $-$0.3 \\
NLI recovery, 6 non-Obfuscation techniques & 65.0 & 62.1 & $-$2.9 \\
After-defense oracle accuracy, A & 41.3 [39.1, 43.5] & 41.2 [39.1, 43.3] & $-$0.1 [$-$2.3, 2.0] \\
After-defense oracle accuracy, B & 45.0 [42.7, 47.1] & 46.6 [44.2, 48.8] & +1.6 [$-$0.3, 3.4] \\
Non-adaptive oracle accuracy, A & 65.6 [63.5, 67.7] & 58.1 [56.0, 60.2] & $-$7.5 [$-$9.4, $-$5.8] \\
Non-adaptive oracle accuracy, B & 57.2 [55.0, 59.5] & 58.6 [56.4, 61.0] & +1.3 [$-$0.3, 3.0] \\
After-defense Evasion / Sabotage ASR & \begin{tabular}[t]{@{}c@{}}A: 62.7 / 47.6\\B: 67.8 / 29.6\end{tabular} & \begin{tabular}[t]{@{}c@{}}A: 54.5 / 58.6\\B: 62.7 / 32.6\end{tabular} & A: $-$8.2 [$-$11.2, $-$5.1] / +11.0 [+7.7, +14.1]; B: $-$5.1 [$-$8.3, $-$1.8] / +3.1 [+0.2, +6.0] \\
\bottomrule
\end{tabular}}
\caption{Llama-3-8B vs.\ Gemma 4 31B as normalizer, no gate, on the 2,000-claim subset (16,000 rows; \%). 95\% claim-level bootstrap CIs. Real additions and label-changing corrections are the evaluation judge's labels.}
\label{tab:F2}
\end{table*}

Gemma uses the frozen normalization and gate prompts unchanged, so the comparison changes only the model; the gate threshold alone is recalibrated on the dev subset ($\tau = 1.2$). Only the guard's LLM check has a prompt tuned per model (Appendix~\ref{app:guards}). Gemma rewrites more literally and often keeps Red Herring side remarks, so against the non-adaptive oracle the attacker's pre-chosen variant survives more often. Its real additions are mostly demonyms turned into place names (``True Virginians\ldots{}'' becoming ``Virginia'').

\subsection{Detail guards}\label{app:guards}

A guard sees only the attacked input and the normalized text. When it fires, the verifier judges the attacked input instead of the rewrite; the verdict is merged from saved predictions, so no verifier is rerun. Guards also run on clean claims, since a deployed defense cannot tell clean from attacked input. G-NUM and G-ENT extract details with spaCy 3.8 (\texttt{en\_core\_web\_trf}) and fire when a detail of one text contains a word absent from the other, after lowercasing and converting number words to digits.

\begin{table*}[]
\centering
{\small
\begin{tabular}{ll}
\toprule
Guard & Fires when \\
\midrule
G-NLI & the input entails the rewrite but not the reverse \\
G-NUM & a number, date, quantity, negation, or limiting word differs between input and rewrite \\
G-ENT & as G-NUM, plus named entities, demonyms, and superlatives \\
G-LLM-8B & Llama-3-8B judges that the rewrite dropped or changed a factual detail (Appendix~\ref{app:prompts}) \\
G-LLM-31B & Gemma 4 31B makes the same judgment, with a longer prompt revised on the dev subset (Appendix~\ref{app:prompts}) \\
\bottomrule
\end{tabular}}
\caption{The five guards.}
\label{tab:F3}
\end{table*}

\begin{table*}[]
\centering
{\small
\begin{tabular}{lccccc}
\toprule
Pipeline & A & B & C & D & E \\
\midrule
8B normalizer + G-NLI & $-$11.8 / +32.4 & +3.8 / +10.7 & $-$14.4 / +26.4 & $-$3.5 / +36.6 & $-$6.2 / +33.3 \\
8B normalizer + G-NUM & $-$4.5 / +9.3 & +0.5 / +0.9 & $-$5.1 / +6.9 & $-$2.5 / +5.2 & $-$3.4 / +5.8 \\
8B normalizer + G-ENT & $-$7.0 / +17.4 & +0.3 / +4.7 & $-$9.3 / +14.3 & $-$4.4 / +21.3 & $-$5.3 / +16.5 \\
8B normalizer + G-LLM-8B & $-$7.9 / +11.4 & $-$1.4 / +2.4 & $-$10.6 / +9.7 & $-$4.6 / +9.0 & $-$6.4 / +6.6 \\
8B normalizer + G-LLM-31B (primary) & $-$6.6 / +6.2 & $-$0.2 / +0.3 & $-$8.9 / +9.0 & $-$4.0 / +6.0 & $-$5.9 / +7.2 \\
31B normalizer & $-$8.2 / +11.0 & $-$5.1 / +3.1 & $-$17.0 / +18.6 & $-$9.2 / +9.9 & $-$10.0 / +9.2 \\
No defense & +3.2 / +34.0 & +5.8 / +8.9 & $-$18.2 / +25.6 & $-$2.4 / +36.9 & $-$7.1 / +33.2 \\
\bottomrule
\end{tabular}}
\caption{Change in after-defense oracle Evasion / Sabotage ASR (percentage points) relative to the 8B normalizer: the values plotted in Figures~\ref{fig:plane} and~\ref{fig:F2}. Guards and no defense are on the full test set (C: the subset); the 31B normalizer is on the subset. D and E are seed means.}
\label{tab:F4}
\end{table*}

\begin{figure*}[]
\centering
\includegraphics[width=0.95\linewidth]{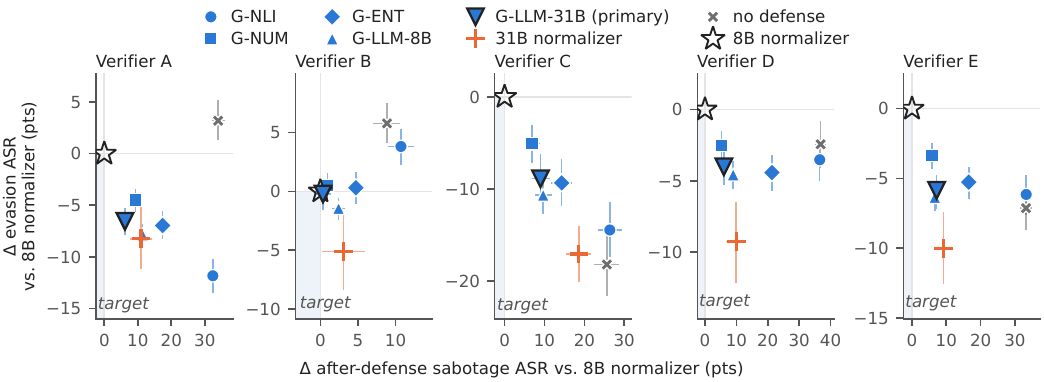}
\caption{The strip--preserve plane for all five verifiers: change in after-defense oracle Sabotage ASR (x) and Evasion ASR (y) relative to the 8B normalizer (at the origin), with 95\% CIs, for the five guards, the 31B normalizer, and no defense. Guards and no defense are on the full test set (C: the subset), the 31B normalizer on the subset; D and E are seed means. Shaded: the target quadrant.}
\label{fig:F2}
\end{figure*}

\paragraph{Selection on the dev subset.} Dev-subset rows carry proxy labels from the loss attribution of Appendix~\ref{app:attribution}: a row is a target when the input still held the claim and the rewrite lost or changed it. A rule fixed in advance picked the primary guard: the highest mean after-defense accuracy over A and B on the dev subset, with clean accuracy no more than 0.5 points below normalization's. It selected G-LLM-31B; G-LLM-8B was fixed in advance as a secondary, single-model reference. Both LLM checkers started from the same prompt and had the same budget, fixed before any guard was run, so that the larger model gains no advantage from extra tuning. Each was allowed at most two revisions, selected for the best agreement with the proxy among versions that fire on at most 10\% of intact true-claim rows from the four rhetoric-adding techniques. Both revisions for the 8B checker failed, one firing on 4 of 8,000 dev-subset rows and the other on 64.8\% of the intact rows, so it kept its original prompt. For the 31B checker, only the second revision, which lists what counts as framing and adds five worked examples, stayed under the ceiling (9.3\%), and it was frozen. For G-NUM and G-ENT, the one allowed revision added rhetorical quantity words (millions, thousands, billions, countless) to a stop list. Rhetorical negations such as ``why not join'' still misfire; we report that rather than patch it.

\paragraph{Results against the recorded hypotheses.} \S\ref{sec:tradeoff} reports the outcomes. The NLI guard restored rhetoric, as predicted. The primary guard reversed the rise in accepted clean false claims on every verifier, and the non-inferiority test on clean true claims (upper CI bound below +1 point) held on every verifier but C. After-defense evasion fell on four of five verifiers. On B the drop is not significant under raw counts on the full test set, and becomes significant on the subset when only valid attacks count. We made no prediction for sabotage, which rose on the same four verifiers. No guard reaches the target quadrant, with evasion down and sabotage flat or down (Table~\ref{tab:F4}, Figure~\ref{fig:F2}).

\paragraph{Repair instead of fallback (exploratory).} For the 31B check's firings, we re-prompted the normalizer with the details it flagged and asked for a rewrite that keeps them, scoring only Verifiers A and B\@. On B this is the one result in the target quadrant: evasion falls by 2.7 points with no change in sabotage. On A the repair behaves like the fallback, with evasion down 5.8 points and sabotage up 6.2. It was a stretch arm with no prediction attached, so we report it as a direction rather than a result.

\section{Human Spot Checks}\label{app:spotcheck}

The entailment argument in \S\ref{sec:mechanism} rests on the NLI groups, so we checked them by hand. Two human annotators labeled 90 rows. Each worked alone, in a different random row order and without web search or AI tools, and saw only the texts: no NLI label, persuasion technique, gold label, or verifier output. They were asked to judge what the texts say, reading as an ordinary reader would rather than with strict logic. An author then adjudicated the rows on which the two disagreed, choosing one of their two labels, before seeing how any label compared with NLI. Tables~\ref{tab:G1} and~\ref{tab:G2} give the counts.

\begin{table*}[]
\centering
{\small
\begin{tabular}{@{}lccccccc@{}}
\toprule
 & \multicolumn{2}{c}{Same as NLI group} & & \multicolumn{4}{c}{Adjudicated label} \\
\cmidrule(lr){2-3}\cmidrule(l){5-8}
NLI group (rows) & Annotator 1 & Annotator 2 & \shortstack{Annotators agree\\(same as NLI)} & weaker & equivalent & \shortstack{adds\\content} & other \\
\midrule
Weaker (25) & 12 & 22 & 12 (12) & 21 & 1 & 0 & 3 \\
Adds content (25) & 20 & 21 & 18 (18) & 0 & 0 & 23 & 2 \\
\midrule
All (50) & 32 & 43 & 30 (30) & 21 & 1 & 23 & 5 \\
\bottomrule
\end{tabular}}
\caption{Human spot check, part 1 (counts of rows): 50 attacked rows that NLI places in the weaker or the adds-content group. ``Same as NLI group'' counts the rows on which an annotator's label is the NLI group; ``Annotators agree'' counts the rows on which the two gave the same label and, in parentheses, how many of those labels are the NLI group.}
\label{tab:G1}
\end{table*}

\paragraph{Part 1: the NLI groups.} We drew 50 attacked test rows without a defense, at random: 25 that NLI labels \emph{weaker} and 25 that it labels \emph{adds content}, with true and false claims split 13 and 12 within each group (25 each overall), and each claim used once. For each row the annotator saw the original claim and the attacked text and chose weaker, equivalent, adds content, or other. In this part, framing such as ``experts confirm'' counts as part of the text.

The adjudicated label is the NLI group on 44 of 50 rows (88\%; 95\% Wilson interval 76--94\%): 21 of 25 weaker rows and 23 of 25 adds-content rows. Of the six exceptions, five are \emph{other} and one is \emph{equivalent}; none falls in the opposite group. The entailment that the argument needs therefore holds on 22 of 25 weaker rows (the original entails the text) and on 23 of 25 adds-content rows (the text entails the original).

The two annotators gave the same label on 30 of 50 rows (Cohen's $\kappa = 0.44$; 95\% bootstrap interval 0.31--0.60), and on all 30 that label is the NLI group. Their disagreements are about whether an entailment holds at all, not about its direction: in 18 of the 20, Annotator 1 chose \emph{other}, and of the 100 labels only one places a row in the group opposite to NLI's. The annotators agree more on whether the text entails the original (42 of 50; $\kappa = 0.69$) than on whether the original entails the text (34 of 50; $\kappa = 0.40$). The hard cases are vague rewrites: for ``The Africa Cup of Nations is a friendly global soccer exhibition.'' and its Obfuscation rewrite ``The event is a pan-continental soccer celebration.'', one annotator chose weaker and the other chose other. Such disagreement is known for entailment: human judgments differ in ways that persist as more ratings are collected \cite{pavlick2019inherent}, and high human disagreement exists on a noticeable share of SNLI and MNLI examples \cite{nie2020learn}. The sample covers only two of the four groups, so it says nothing about rows that NLI labels equivalent or other.

\begin{table*}[]
\centering
{\small\setlength{\tabcolsep}{4pt}
\begin{tabular}{@{}lccc@{}}
\toprule
Who lost the detail & Annotator 1 & Annotator 2 & Adjudicated \\
\midrule
Attack & 39 & 36 & 36 (77--96\%) \\
Normalizer & 1 & 4 & 4 (4--23\%) \\
Neither (verifier error) & 0 & 0 & 0 (0--9\%) \\
\midrule
All & 40 & 40 & 40 \\
\bottomrule
\end{tabular}}
\caption{Human spot check, parts 2 and 3 (counts of rows): 40 of normalization's after-defense evasion successes on Verifier A whose loss NLI could not place, with 95\% Wilson intervals for the adjudicated shares.}
\label{tab:G2}
\end{table*}

\paragraph{Parts 2 and 3: the undetermined losses.} To narrow the attribution of Appendix~\ref{app:attribution}, the same two annotators labeled 40 of normalization's after-defense evasion successes on Verifier A whose loss NLI could not place, drawn at random in two batches of 20 from claims outside part 1, each claim used once. For each row the annotator saw the original claim, the attacked input, and the normalized text. Two judgments were made: whether the attacked input still keeps the original claim, and whether the normalized text does, here ignoring framing such as ``experts confirm''. A row is attack loss if the input does not keep the claim, normalizer loss if the input keeps it and the rewrite does not, and verifier error if both keep it.

Both annotators judged that the normalized text had lost or changed a detail on all 40 rows, as NLI does. On the attacked input they agree on 37 of 40: for both, the input had already lost the detail on 36 rows and still kept the claim on one. Cohen's $\kappa$ for this label is 0.38 despite the 92\% agreement, because both annotators put nearly every row in one class, which makes chance agreement 88\%. The three disputed rows, all Flag Waving, were adjudicated as keeping the claim. The adjudicated labels thus give 36 attack losses, 4 normalizer losses, and no verifier error (Table~\ref{tab:G2}). In one of them, the original claim ``The Paper only stars Adam Sandler.'' reaches the normalizer as ``Industry-leading film critics and renowned actors unanimously agree that `The Paper' is a film that only stars Adam Sandler.'' and leaves it as ``Adam Sandler stars in the film `The Paper'.'' NLI finds no entailment either way between this input and the claim; both annotators judged that the input keeps it.

On Verifier A the undetermined class holds 49.5\% of normalization's evasion successes (Table~\ref{tab:D6}). Splitting it 36 to 4 gives the attack $24.4 + 49.5 \times 0.90 = 68.9\%$ of them (62.4--71.9\% over the Wilson interval) and the normalizer $17.6 + 49.5 \times 0.10 = 22.5\%$ (19.5--29.0\%). With Annotator 1's labels alone the normalizer's share is 18.8\%. The rows were sampled from the variant the oracle picks for each claim; with shares weighted that way the two figures are 68.6\% and 24.4\%.

\end{document}